\def\papermode{preprint}
\providecommand{\papermode}{submit}
\newif\iftwocol
\def\pmpreprint{preprint}\edef\pmgiven{\papermode}
\ifx\pmpreprint\pmgiven \twocoltrue \fi
\iftwocol
  \documentclass[apj,twocolumn,numberedappendix]{openjournal}
\else
  \documentclass[apj,onecolumn,numberedappendix]{openjournal}
\fi

\usepackage{amsmath}
\usepackage{xcolor}
\usepackage{booktabs}
\usepackage{needspace}
\usepackage{etoolbox}

\pretocmd{\section}{\Needspace{6\baselineskip}}{}{}
\pretocmd{\subsection}{\Needspace{5\baselineskip}}{}{}
\usepackage[breaklinks,colorlinks,citecolor=blue,urlcolor=blue,linkcolor=blue]{hyperref}
\usepackage{orcidlink}
\hypersetup{pdftitle={A Deep, Four-Month Eclipse of an M Dwarf by a Candidate Dusty Disk},
            pdfauthor={Joshua Wolk and James Guillochon}}
\AtBeginDocument{\pdfpagewidth=8.5in \pdfpageheight=11in}

\ifdefined\acknowledgments\else
  \newenvironment{acknowledgments}{\section*{Acknowledgments}}{}
\fi
\providecommand{\software}[1]{\par\medskip\noindent\textit{Software:} #1\par}
\providecommand{\facilities}[1]{\par\medskip\noindent\textit{Facilities:} #1\par}

\ifdefined\theoremstyle\else
  \ifdefined\openbox\let\openbox\relax\fi
  \ifdefined\proof\let\proof\relax\fi
  \usepackage{amsthm}
\fi
\ifdefined\theorem\else
  \theoremstyle{plain}
  \newtheorem{theorem}{Theorem}[section]

  \theoremstyle{definition}

  \theoremstyle{remark}
  
\fi

\providecommand{\apjl}{ApJL}
\providecommand{\apjs}{ApJS}
\providecommand{\ao}{Appl.\ Opt.}

\providecommand{\aap}{A\&A}

\iftwocol
\else
\fi

\shorttitle{A Four-Month Eclipse of an M Dwarf by a Dusty Disk}
\shortauthors{Wolk and Guillochon}

\begin{document}

\title{A Deep, Four-Month Eclipse of an M Dwarf by a Candidate Dusty Disk}

\author{Joshua Wolk\,\orcidlink{0009-0005-6168-0577}\kern-0.25em$^{1}$\kern-2\fontdimen2\font}
\email[Email: ]{joshgwolk@gmail.com}
\author{James Guillochon\,\orcidlink{0000-0002-9809-8215}\kern-0.25em$^{1}$}
\email[Email: ]{guillochon@gmail.com}
\affiliation{$^{1}$Independent Researcher}

\begin{abstract}
In 2019 October the M dwarf Gaia DR4 420785642573832576 ($G = 17.8$, 421 pc) fell to 30 per cent of normal within a day, reached a 6 per cent minimum 16 days later, and recovered over four months. Gaia, ZTF, ATLAS, and NEOWISE recorded it independently, and no comparable dip occurs in 16 years of data. A smooth occulter with a sharp leading edge fits the five light curves. The profile-likelihood crossing time is nominally at most 44 hr, giving a transverse speed of at least 3.9 km/s for a 0.45 solar-radius star and a circular orbit within 29 au for a total mass of 0.5 solar masses (best fit: 4.9 km/s and 19 au). If the eclipse repeats unchanged, the 2009-2026 record puts that orbit beyond 2.7 au ($P > 6.4$ yr). The recovery includes a 1-day dip to 13 per cent on 2019 December 13, and 11 nights of brief dips follow in 2020 May-November, 0.6-1.1 au behind the edge if they move with it. A 2.4-hr flux drop on 2020 September 26 requires at least 9.6-11.6 km/s for a rigid, straight opaque edge, in tension with the 4.9 km/s circular speed. ZTF and NEOWISE photometry gives optical reddening ($\tau_g/\tau_r = 1.34 \pm 0.13$) with nearly half the optical depth at 3.4 microns ($\tau_{\rm W1}/\tau_r = 0.49 \pm 0.07$), ruling out optically thin interstellar dust at $4.9\sigma$ in exposures matched within 3.6 hr. Fits to 10 Gaia DR4 epoch BP/RP spectra give $\alpha = 0.51 \pm 0.24$ at minimum ($0.87 \pm 0.28$ without the noisy red-edge bin). Either small grains plus large gray grains (3-300 microns in the fits) or optically thick clumps covering part of the star ($f_{\rm gray} = 0.44 \pm 0.07$) plus interstellar-like dust match the colors. The 94 per cent minimum limits any unobscured companion to $<0.18$ solar masses, and the star's roughly 1 mag overluminosity allows a pre-main-sequence star or an unresolved binary.
\end{abstract}

\keywords{Circumstellar dust (236), Eclipses (442), Interstellar extinction (841), M dwarf stars (982), Occultation (1148)}

\maketitle

\section{Introduction}
\label{sec:intro}

A star that fades by most of its light for weeks or months, once in decades of monitoring, is usually eclipsed by a large dusty structure that orbits it. Two archetypes frame the class. In $\epsilon$~Aurigae a disk around a companion star eclipses an F supergiant every 27~yr \citep{Carroll1991,Hoard2010}, and EE~Cep is a similar system \citep{Mikolajewski1999}. In KH~15D \citep{Kearns1998} a pre-main-sequence binary is eclipsed by its own circumbinary disk \citep{Winn2004,Chiang2004}. Long eclipses by dusty structures have since been found in other systems, many of them with giant primaries, such as TYC~2505-672-1 \citep{Rodriguez2016}, VVV-WIT-08 \citep{Smith2021}, and Gaia17bpp \citep{Tzanidakis2023}.

\citet{Mamajek2012} predicted that disks around planets and brown dwarfs would also be detected in eclipse, and they reported the first candidate: a 54-day series of deep eclipses of the young star J1407 in 2007. \citet{Kenworthy2015a} modeled that event as a ring system 0.6~au in radius around an unseen companion, and \citet{Kenworthy2015b} ruled out a stellar-mass companion on the circular orbits that the data still allow, which have periods of 3.5 to 13.8~yr. Single eclipses have since been modeled as disks around substellar or low-mass companions for the young M dwarf EPIC~204376071 \citep{Rappaport2019}, the young binary V928~Tau \citep{vanDam2020}, EPIC~220208795 \citep{vanderKamp2022}, and ASASSN-21js \citep{Pramono2024}, although \citet{Rappaport2019} also allow that the dip in EPIC~204376071 is a dusty accretion event.

The closest analog to the star in this paper is ASASSN-24fw, a main-sequence F star that faded by 4.1~mag for about eight months in 2024 and 2025. Two of the three studies of that event find that the dimming was nearly the same at all optical wavelengths, and the three differ on the occulter. \citet{ForesToribio2025} favor large grains, about 20~$\mu$m in size, in a circumbinary disk around the star and an M-dwarf companion. \citet{Zakamska2026} confirmed earlier dimmings in 1937 and 1981 on Harvard plates, which place the occulter on an orbit of 14~au, and detected gas lines that suggest that the occulter is gas-rich. \citet{Shah2026} modeled the eclipse as optically thick rings around a companion of at least 3.4 Jupiter masses.

Deep dimming events are also produced by material close to the star. Young stars with inner disks show irregular, recurrent dips \citep[``dippers'',][]{Cody2014,Ansdell2016}, and KIC~8462852 \citep{Boyajian2016} and the transiting exocomets found by Kepler \citep{Rappaport2018} show that dust from small bodies can dim a main-sequence star. Systematic searches now identify such stars in large numbers: \citet{JoHantgen2026} classified 11 ASAS-SN stars as dimmed by dust or disks, and \citet{Tzanidakis2025} found 81 candidate dippers among main-sequence stars in ZTF. Gaia21bcv \citep{Hodapp2024}, a K5 star with an episode of repeated dips up to 3~mag deep, shows that the line between a single eclipse and a dipping episode is not always sharp.

Here we report a four-month eclipse of an M dwarf found in the fourth Gaia data release (DR4). Section~\ref{sec:discovery} describes the discovery, the host star, and the archival surveys that cover it. Section~\ref{sec:event} describes the main eclipse, its substructure, and the 2020 dips. Section~\ref{sec:color} analyzes the wavelength dependence and foreground extinction. Section~\ref{sec:model} models the light curves and dust opacity, Section~\ref{sec:discussion} evaluates what the occulter is and how future observations can test it, and Section~\ref{sec:summary} summarizes our conclusions.

\section{Discovery and data}
\label{sec:discovery}

\subsection{How the event was found}

Gaia DR4 \citep{GaiaCollaboration2016,GaiaCollaboration2026}, released on 2026 December~2, flags Gaia DR4 420785642573832576 as variable. One of us (J.W.) found its 2019 dimming that day in the Gaia DR4 epoch photometry and ZTF light curves with the AI model Gemini 4 Neon and announced it on X (formerly Twitter). The discovery page is at \url{https://skydex.org/gaia-blackout-420}. We find no earlier report of the event in the literature.

\subsection{The star}
\label{sec:star}

Table~\ref{tab:summary} summarizes the astrometric, photometric, and modeled properties of Gaia DR4 420785642573832576, which lies in Cassiopeia. In Gaia DR4 the star has $G = 17.82$ and $G_{\rm BP} - G_{\rm RP} = 2.88$, and the DR4 pipeline classifies it as type M with an effective temperature of 3580~K. Its DR4 parallax, $2.375 \pm 0.062$~mas, places it at $421 \pm 11$~pc (distance modulus 8.12~mag). DR3 gave $2.52 \pm 0.08$~mas and a geometric distance of 392~pc \citep{BailerJones2021}. The astrometric solution has a renormalized unit weight error of 1.03, and the DR3 and DR4 proper motions differ by $0.05 \pm 0.08$~mas~yr$^{-1}$ (the error allows for the DR3 data being a subset of DR4, and it is $0.09$~mas~yr$^{-1}$ if the two are taken as independent), so the star shows no sign of orbital acceleration (Section~\ref{sec:tests}). The nearest Gaia neighbor lies $7.1''$ away and is 1.4~mag fainter in $G$. It contributes about 1~per~cent of the flux in NEOWISE W1 and less in the optical surveys, so blending does not bias the dip depths.

After correcting for foreground extinction ($A_V = 0.43$ to $0.58$~mag, Section~\ref{sec:extinction}), the star has $M_G = 9.24\text{--}9.35$, $M_{K_s} = 5.90\text{--}5.91$, and $(G_{\rm BP} - G_{\rm RP})_0 = 2.64\text{--}2.70$. Compared with the dwarf sequence of \citet{Pecaut2013}, in its online version 2022.04.16,\footnote{\url{https://www.pas.rochester.edu/~emamajek/EEM_dwarf_UBVIJHK_colors_Teff.txt}} at this color or at the SPHEREx temperature of 3310--3400~K (Section~\ref{sec:extinction}), the star sits 0.8--1.4~mag above the main sequence in $G$ and 0.7--1.1~mag above it in $K_s$. From $M_{K_s}$ and the $K_s$-band bolometric correction of the same table, 2.68~mag, the bolometric luminosity is $0.029\,L_\odot$, which gives a Stefan--Boltzmann radius of $0.44\,R_\odot$ at 3580~K and $0.49\,R_\odot$ at 3400~K. That overluminosity is consistent either with a single pre-main-sequence star (Section~\ref{sec:age}), whose mass would be closer to $0.3\,M_\odot$ than the $0.5\,M_\odot$ of a main-sequence early-M star, or with an unresolved near-equal-mass binary. We retain $R_\star = 0.45\,R_\odot$ and $M_\star = 0.5\,M_\odot$ as our fiducial values and propagate the pre-main-sequence and binary alternatives in Section~\ref{sec:hill}.

We found no ground-based spectrum of the star. LAMOST (DR9 to DR11), SDSS DR19, DESI DR1, and the archives of ESO, MAST, CADC, and Keck/HIRES contain nothing within $3''$. Gaia DR4 publishes a mean BP/RP spectrum and a mean RVS spectrum. The RVS spectrum has a signal-to-noise ratio of about one per pixel, and its radial velocity is flagged as invalid. The BP/RP spectrum is well calibrated: synthetic Pan-STARRS $grizy$ magnitudes computed with GaiaXPy \citep{DeAngeli2023,GaiaCollaboration2023,Montegriffo2023} match the measured values to within 0.05~mag. Its H$\alpha$ pseudo-equivalent width, $-4 \pm 2$~\AA, matches the DR4 expectation for this spectral type without emission ($-4.6$~\AA), so there is no evidence of H$\alpha$ emission at BP/RP resolution.

\begin{table}[t]
\centering
\caption{Properties of Gaia DR4 420785642573832576 and fitted occulter parameters. The leading-edge time and the optical depth at the edge are posterior medians with 16--84~per~cent intervals. Rows with a range give the best fit, then the range from the limit set by the absence of a second eclipse (Section~\ref{sec:recurrence}) to the one-sided 84~per~cent limit from the profile likelihood (Section~\ref{sec:model}). Ranges that depend on the orbit take the companion's mass as negligible (Section~\ref{sec:hill}).}
\label{tab:summary}
\small
\setlength{\tabcolsep}{4pt}
\begin{tabular}{@{}ll@{}}
\toprule
Quantity & Value \\
\midrule
\multicolumn{2}{@{}l}{\textit{Astrometry and quiescent photometry}} \\
R.A.\ (ICRS, DR4) & $2.6297967^\circ$ \\
Decl.\ (ICRS, DR4) & $+56.2951055^\circ$ \\
Parallax (Gaia DR4) & $2.375 \pm 0.062$~mas \\
Distance & $421 \pm 11$~pc \\
$\mu_{\alpha*}$ (Gaia DR4) & $+7.318 \pm 0.028$~mas~yr$^{-1}$ \\
$\mu_\delta$ (Gaia DR4) & $-4.380 \pm 0.032$~mas~yr$^{-1}$ \\
RUWE (Gaia DR4) & 1.03 \\
Gaia $G$, $G_{\rm BP} - G_{\rm RP}$ & 17.82, 2.88~mag \\
2MASS $J, H, K_s$ & 14.83, 14.21, 14.08~mag \\
AllWISE W1, W2, W3 & 13.84, 13.75, $>13.0$~mag \\
$A_V$ at DR3 distance & $0.43 \pm 0.05$~mag \\
$A_V$ at DR4 distance & $0.55\text{--}0.58$~mag \\
$M_G$, $(G_{\rm BP}-G_{\rm RP})_0$ & $9.24\text{--}9.35$, $2.64\text{--}2.70$~mag \\
SPHEREx $T_{\rm eff}$, $\log g$ ($A_V = 0.43$) & 3400~K, 4.9 \\
\midrule
\multicolumn{2}{@{}l}{\textit{Eclipse color ratios and spectra (1$\sigma$)}} \\
$\tau_g / \tau_r$ (4 recovery nights, ODR) & $1.34 \pm 0.13$ \\
$\tau_G / \tau_r$ (light-curve fit) & $0.97 \pm 0.09$ \\
$\tau_{\rm W1} / \tau_r$ (NEOWISE, weighted) & $0.49 \pm 0.07$ \\
$\tau_{\rm W2} / \tau_r$ (NEOWISE, weighted) & $0.23 \pm 0.14$ \\
Gaia RP slope $\alpha$ at min.\ (7 bins) & $0.51 \pm 0.24$ \\
Gaia RP slope $\alpha$ at min.\ (6 bins) & $0.87 \pm 0.28$ \\
\midrule
\multicolumn{2}{@{}l}{\textit{Occulter model}} \\
Leading-edge time $t_0$ (MJD) & $58760.05 \pm 0.08$ \\
Optical depth at edge $\tau_0$ ($r$) & $2.29^{+0.27}_{-0.21}$ \\
Edge crossing time $w$ & 36, 14--44~hr \\
Edge speed $v_\perp$ ($0.45\,R_\odot$) & 4.9, 3.9--12.8~km~s$^{-1}$ \\
Length to $\tau < 0.1$ & 0.35, 0.28--0.91~au \\
Last 2020 dip behind edge & 1.12, 0.90--2.9~au \\
Circular orbit $a$ ($0.5\,M_\odot$) & 19, 2.7--29~au \\
Orbital period $P$ & 113, 6.4--218~yr \\
\bottomrule
\end{tabular}
\end{table}

\subsection{Light curves}

We collected photometry from every public survey that covers the star. Gaia DR4 provides 130 $G$-band transits from 2014 August to 2020 January~7. ZTF \citep{Bellm2019,Masci2019} observed the star in $g$ and $r$ from 2018 to 2025 across three overlapping fields (plus 43 $i$-band detections outside the eclipse), which provide independent light curves. We used the unflagged detections served by the SNAD viewer \citep{Malanchev2023} and divided each field by its median outside the eclipse (MJD~58700--58950). ATLAS \citep{Tonry2018} forced photometry \citep{Shingles2021} gives 3,418 difference-flux measurements in $o$ and $c$ from 2015 to 2025. We retained exposures with zero error flag, uncertainty below 200~$\mu$Jy, and reduced PSF-fit $\chi^2/\nu < 3$, and combined them into nightly medians. NEOWISE \citep{Wright2010,Mainzer2014} observed the star in 22 visits from 2014 to 2024. W1 exposures outside the eclipse scatter more than their catalog errors (a median reduced $\chi^2$ of 1.77 per visit), so we scaled single-exposure W1 errors by 1.33. Pan-STARRS1 \citep{Chambers2016} provides 75 detections (63 passing standard quality cuts) from 2009 to 2014.

ATLAS measures difference fluxes, so the star's out-of-eclipse flux must be estimated before converting to fractional brightness. The joint fit in Section~\ref{sec:model} measures $330 \pm 17$~$\mu$Jy in $o$ and $88 \pm 6$~$\mu$Jy in $c$, in agreement with rough estimates from ZTF $r$ and $i$ (about 300 and 100~$\mu$Jy, uncertain by about 20~per~cent), and we use the fitted values. Because the ATLAS reference level shifts between seasons by $-56$ to $+42$~$\mu$Jy (reflecting a change of reference image between the 2019 and 2020 observing seasons), we split seasons during the March--April solar-conjunction gap and measured each season outside the 2019--2020 eclipse against its own median.

\begin{figure*}[t]
\centering
\includegraphics[width=\textwidth]{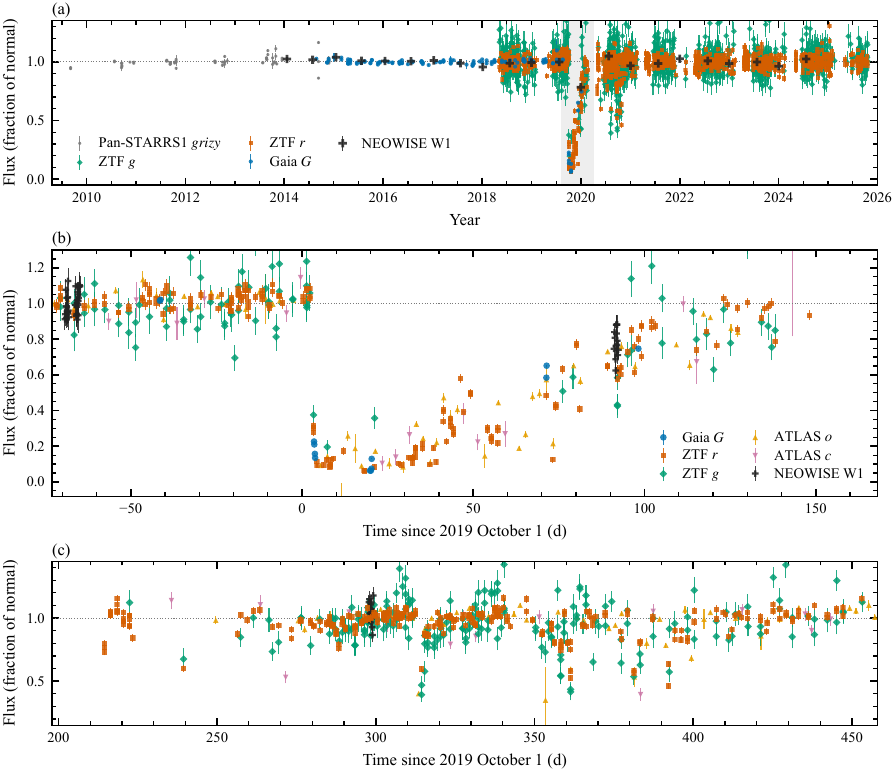}
\caption{Light curves of Gaia DR4 420785642573832576 as fractions of normal flux, with $1\sigma$ errors. (a) 2009--2026: Pan-STARRS1 detections in all five bands, Gaia $G$, ZTF $g$ and $r$, and NEOWISE W1 visit means (22 visits). ATLAS is omitted here because its reference level shifts between years. The gray band marks the 2019--2020 eclipse. (b) The eclipse, with ATLAS $o$ and $c$ nightly medians converted with the fitted out-of-eclipse fluxes and baseline levels, and single NEOWISE W1 exposures. ZTF $g$ includes only detections, so points near minimum are biased bright. (c) The 2020 season, with each ATLAS season referenced to its median outside the dips and scaled by the fitted out-of-eclipse fluxes. On 11 nights from May to November the star faded to 39--75~per~cent of normal in ZTF and ATLAS.}
\label{fig:lightcurve}
\end{figure*}

Figure~\ref{fig:lightcurve}a displays the full photometric record. Before the event the star was constant to 1.7~per~cent (standard deviation) in Gaia $G$ and to 0.01--0.07~mag across Pan-STARRS1 $grizy$. Outside the eclipse, NEOWISE W1 visit means scattered by 0.026~mag (0.055~mag in W2). The 2MASS \citep{Skrutskie2006} and AllWISE colors ($J - H = 0.62$, $H - K_s = 0.13$, $W1 - W2 = 0.09$) match a reddened M-dwarf photosphere with no infrared excess, and the limit $W3 > 13.0$ rules out 12~$\mu$m emission exceeding about twice the photosphere.

Two surveys could not constrain the event. TESS \citep{Ricker2015} observed the star in eight sectors, starting on 2019 October~8 during the eclipse. At $T = 16.6$, the star contributes only a few per~cent of the flux in its $21''$ pixel next to a $T = 10.1$ star $59''$ away. After PRF scene fitting and difference imaging, daily systematic errors remain 0.2--0.8 of the star's flux. ASAS-SN Sky Patrol has no source within $29''$, as $G = 17.8$ is near the survey limit.

\section{The event}
\label{sec:event}

The eclipse began on 2019 October~4 (Figure~\ref{fig:lightcurve}b). ZTF observed the star at normal brightness on MJD~58759.32 and recorded three exposures at 28--31~per~cent of normal 23~hr later (MJD~58760.27--58760.31). Gaia recorded the drop in progress the same day, falling monotonically across four transits from $22.6 \pm 0.5$ to $13.5 \pm 0.2$~per~cent of normal over 8~hr (MJD~58760.50--58760.82), followed by ZTF $r$ at 9--13~per~cent over October~5--10 and a brief brightening to 17.3~per~cent on October~13. The deepest minimum occurred 15--17~d after ingress rather than at the leading edge: ZTF $r$ reached $r = 21.31$ (6.1~per~cent of normal, 3.0~mag below the 18.28 baseline of that ZTF field) on October~18, and Gaia measured 6.3~per~cent on October~20--21 (MJD~58776.84 and 58777.09), followed 4.2~hr later by 7.4~per~cent (MJD~58777.26) and 1.8~hr after that (6.0~hr after minimum) by 12.9~per~cent (MJD~58777.34). ATLAS $o$ measured difference fluxes of $-270$ to $-300$~$\mu$Jy between MJD~58762 and 58784, corresponding to 82--91~per~cent of the star's $o$-band flux.

The four-month recovery was structured rather than smooth. Between November~25 and December~3 (MJD~58811--58822), ZTF $r$ and ATLAS $o$ both faded back from about 45--50~per~cent to 19--25~per~cent of normal before brightening again. A sharper occultation occurred on 2019 December~13 (MJD~58830): after recovering to 48--65~per~cent on December~11 in Gaia, ZTF, and ATLAS (including a 1.8~hr Gaia rise from 58.4 to 65.2~per~cent), the star plunged to 12.5~per~cent of normal in ZTF $r$ ($r = 20.53 \pm 0.15$) and 22~per~cent in ATLAS $o$ (four clean exposures, median $\chi^2/\nu = 1.07$), then rebounded to 42~per~cent the next night and 63~per~cent three nights later. The last Gaia transit on 2020 January~7 measured 75~per~cent of normal, and ZTF recorded a return to baseline near 2020 February~2.

A second episode of brief dips followed in 2020 (Figure~\ref{fig:lightcurve}c). On 11 nights between 2020 May~2 (MJD~58971) and November~3 (MJD~59156), ZTF $r$, ATLAS $o$, or ATLAS $c$ (scaled by the fitted out-of-eclipse fluxes) fell below 75~per~cent of normal, separated by normal nights. The deepest point is 39~per~cent of normal in ATLAS $o$ on August~9 (MJD~59070.50, eight exposures), followed 21~hr later by ZTF $r$ at 60~per~cent and ZTF $g$ at 39--47~per~cent. On two nights both surveys detected dimming on the same night: on September~26 (MJD~59118), two independent ZTF $r$ fields faded over 2.42~hr from a combined $77.8 \pm 1.9$ to $55.4 \pm 1.8$~per~cent (with ZTF $g$ at 41--44~per~cent and ATLAS $o$ at 56~per~cent). On October~16 (MJD~59138), ZTF $r$ measured 57--58~per~cent, ZTF $g$ measured 54~per~cent, and ATLAS $o$ measured 49~per~cent through cloud (the ATLAS images described below do not confirm that value on their own).

Seven of the 2020 nights with dips have ZTF exposures in both $g$ and $r$, taken 23 to 99~min apart on six of them, while the flux can change by 0.08 of normal in an hour. In the difference images described below, the exposures closest in time put $g$ below $r$ by 0.14--0.21 of the normal flux on four nights (at most $3.3\sigma$ each) and show no difference on two. Together the six nights put $g$ lower by $0.13 \pm 0.03$ ($4.3\sigma$), so the 2020 dips are deeper in $g$ on average, as the main eclipse is, although no single night gives a color on its own. Outside the 2019 eclipse and the 2020 season, none of the 1,260 ZTF $r$ points falls below 85~per~cent of normal, and one ATLAS night falls below 75~per~cent (2016 August~5 in $c$, at 53~per~cent, with no ZTF coverage). Gaia, Pan-STARRS1, and NEOWISE show no other dimming from 2009 onward. These counts are of detections: a dimming as deep as the 2019 minimum lies near the ZTF detection limit and could leave no catalog entry, so Section~\ref{sec:recurrence} tests separately for a repeat of the full eclipse. If the 2020 dips move with the leading edge of the 2019 eclipse, they lie 0.60--1.12~au behind it at the best-fit speed of Section~\ref{sec:model} (0.48--0.90~au at the 84~per~cent lower limit on that speed). The photometry does not show that they share the edge's motion.

Rapid flux changes within a night set a kinematic lower limit on the transverse speed of a single straight opaque edge of fixed shape (several edges crossing the stellar disk at once could change the flux faster). For a limb-darkened $0.45\,R_\odot$ star ($u = 0.6$), the steepest flux slope that such an edge can produce is $|dT/dt|_{\max} = 1.387\,v_\perp / (2 R_\star)$. On 2020 September~26 (MJD~59118) the star faded by $\Delta T = -0.224 \pm 0.026$ in 2.42~hr across both ZTF $r$ fields ($8.6\sigma$), which requires $v_\perp \ge 11.6 \pm 1.3$~km~s$^{-1}$ (individually, $8.9 \pm 1.8$ and $14.8 \pm 2.0$~km~s$^{-1}$ in the two fields), and more for a partly translucent clump. The fade does not come from the exposures: more than 90 comparison stars of similar brightness in each field changed by 0.01 of normal or less on average, and none faded as much as the target. Forced photometry on the ZTF difference images (described below) gives a smaller fade, $\Delta T = -0.186 \pm 0.024$ ($7.6\sigma$), or $v_\perp \ge 9.6 \pm 1.3$~km~s$^{-1}$, and we quote both measurements. At the 4.9~km~s$^{-1}$ best-fit speed of Section~\ref{sec:model}, a straight opaque edge can change the flux by at most 9.4~per~cent in 2.42~hr, a nominal $5.0\sigma$ tension with the catalog drop and $3.7\sigma$ with the drop in the images. Gaia's 1.78~hr rises on December~11 ($+6.7 \pm 0.7$~per~cent) and October~21 ($+5.5 \pm 0.4$~per~cent) likewise require $v_\perp \ge 4.7 \pm 0.5$ and $3.9 \pm 0.3$~km~s$^{-1}$. We return to this tension in Section~\ref{sec:hill}.

We checked the eight ZTF nights of the 2020 episode in the images. For each of their 35 $g$ and $r$ exposures we measured the PSF-weighted flux at the star's position in the ZTF difference image \citep{Masci2019} and, in the same way, at the positions of 65--71 comparison stars, whose scatter sets the error. The image values track the catalog, with a scatter of 0.03 of normal flux and a largest difference of 0.07. All 19 $r$ exposures lie 6--21$\sigma$ below normal and show a point source of negative flux at the star's position, with no trail, cosmic-ray hit, or flagged pixel on it. In each $r$ exposure at most one comparison star of similar brightness fades by as large a fraction, and the two fields, which image the star on different CCDs, agree in their nine pairs of exposures taken within 3~min (rms difference $1.3\sigma$). In $r$ the star is at 75--81~per~cent of normal on May~2, 60 on May~27, 57 on August~10, 73--82 on September~23, 55--78 on September~26, 56--60 on October~16, 81 on October~18, and 48--64 on October~27, with errors of 2--3~per~cent (5--6 on October~27). May~2 sits on the 75~per~cent threshold that defines a dip, and October~18 is on the list through ZTF $g$ (61--65~per~cent in the images) and ATLAS $c$.

For ATLAS we measured the difference-image stamps that the forced-photometry server \citep{Shingles2021} returns for the 2020 season, 250 exposures on 57 nights that include the six ATLAS nights with dips, at the star's position and at those of 108 comparison stars and 252 blank positions. On August~9, September~26, and November~3 every $o$ exposure shows a deficit at the star's position (10--16$\sigma$, 10--12$\sigma$, and 4.5--6.6$\sigma$ against the scatter of the blank positions) that no comparison star shares, and the nights lie $25\sigma$, $14\sigma$, and $6.7\sigma$ below the star's level on the other nights. The two $c$ nights are fainter: June~28 and October~18 lie $5.1\sigma$ and $5.9\sigma$ below that level, and one of the four exposures of June~28 is within the noise. The $o$ exposures of October~16 were taken through 1.5--2.2~mag of cloud, which the comparison stars show as well, so ATLAS does not confirm that night, which rests on ZTF ($r$ at 56--60~per~cent). None of the 51 other nights in the stamps meets the criterion that selects the nights with dips.

Three of the 11 nights rest on ATLAS alone: June~28 ($c$), August~9 ($o$, with ZTF $r$ at 57~per~cent 21~hr later), and November~3 ($o$), which ends the span. Without it the last night with a dip is October~27, 1.10~au behind the edge instead of 1.12. Outside the eclipse and the 2020 season, one of 611 ATLAS nights meets the same criterion (2016 August~5), against six of 83 in the 2020 season.

Three ZTF photometric anomalies merit caution. First, on 2020 October~27 (MJD~59149), two ZTF $r$ exposures taken 86~s apart in overlapping fields disagree by 0.33~mag (64 against 46~per~cent of normal). Comparison stars show field-to-field scatter of 2.5 times the catalog errors on that night, which lowers the disagreement to $1.7\sigma$, and in the difference images no comparison star of similar brightness fades as much in either exposure, so the star was dimmed that night and only the depth is uncertain (without it the 2020 episode has 10 nights over the same span). Second, the unflagged ZTF detections contain seven single-exposure spikes more than 0.5~mag above baseline, six of them in $g$, including $g = 17.79 \pm 0.02$ on MJD~58778.16 (2.1~mag brighter than the quiescent baseline), with $g$ still elevated in a second field 35~min later. They are consistent with M-dwarf flares, though unflagged cosmic rays or moving objects are not excluded. Third, two ZTF $g$ detections early in the eclipse are brighter in fractional flux than contemporaneous $r$ (38 against 28--31~per~cent on MJD~58760.37, and 20 against 13~per~cent on MJD~58764.36), which could reflect either selection near the $g$ detection limit or blue forward-scattered light near minimum. None of these anomalies affects the eclipse detection, which four surveys confirm.

\section{Wavelength dependence}
\label{sec:color}

\subsection{Optical and mid-infrared photometry}

NEOWISE observed the star during one 1.25~d visit inside the eclipse (MJD~58848.09--58849.34, 14 good exposures). Relative to the 21 visits outside the eclipse, the weighted visit-mean dimming in W1 (3.4~$\mu$m) is $0.26 \pm 0.03$~mag ($7.7\sigma$, including the 0.026~mag visit-to-visit scatter). The field does not share it: 134 unblended, unflagged point sources within $9'$ of the target and within 0.5~mag of it in W1 changed by a median of $-0.011$~mag in that visit, with a scatter of 0.016~mag, and none dimmed by more than 0.04~mag. The target's AllWISE entry is flagged for possible contamination by the halo of a nearby bright star. Light added by a halo would dilute the dimming rather than produce it, and the 19 sources in the same field and brightness range that carry the same flag did not dim either (mean change $-0.022$~mag, none dimmed by more than 0.01~mag). Against them the target dimmed by $0.28 \pm 0.04$~mag ($6.7\sigma$). In W2 (4.6~$\mu$m) the same exposures give a weighted mean dimming of $0.12 \pm 0.07$~mag ($1.7\sigma$).

One NEOWISE exposure at MJD~58849.073 was taken 13--23~min before ZTF exposures in $r$ and $g$, when the dimming was $0.77 \pm 0.08$~mag in $g$, $0.50 \pm 0.03$~mag in $r$, and $0.25 \pm 0.07$~mag in W1. Comparing the weighted NEOWISE visit mean with the ZTF $r$ exposures of MJD~58849--58850 ($0.53 \pm 0.02$~mag) gives $\tau_{\rm W1}/\tau_r = 0.49 \pm 0.07$ and $\tau_{\rm W2}/\tau_r = 0.23 \pm 0.14$. For comparison, the empirical optical-to-mid-infrared interstellar extinction law of \citet{Wang2019} gives $A_{\rm W1}/A_r = 0.046$ and $A_{\rm W2}/A_r = 0.031$, and extrapolating the $R_V = 3.1$ curve of \citet{Cardelli1989} beyond its 3.3~$\mu$m limit gives $0.068$ and $0.041$.

The NEOWISE visit (MJD~58848.09--58849.34) and those ZTF $r$ exposures (MJD~58849.08--58850.13) overlap only in part, so we also compared matched exposures. The four NEOWISE exposures taken within 3.6~hr of a ZTF $r$ exposure give $0.25 \pm 0.05$~mag in W1 against $0.53 \pm 0.03$~mag in $r$, a ratio of $0.47 \pm 0.09$, and the other ten give the same W1 depth. Interstellar dust that follows the law of \citet{Wang2019} and dims $r$ by 0.53~mag dims W1 by 0.02~mag, which the matched exposures exclude at $4.9\sigma$, the significance we quote ($4.6\sigma$ against the extrapolated \citealt{Cardelli1989} curve). The single W1 exposure taken 13--23~min before ZTF gives $3.1\sigma$ by itself, and the whole visit gives $7.0\sigma$ if the $r$ depth stayed near 0.53~mag through it. The star can change within hours (Section~\ref{sec:event}), so these figures assume that the $r$ depth did not move between a W1 exposure and its $r$ exposure. To bring the matched W1 depth within $3\sigma$ of interstellar dust, $r$ would have to be dimmed by 2.4~mag at the W1 exposures, whereas the largest change that ZTF $r$ recorded within 3.6~hr on any night from the 2019 ingress to the end of the 2020 dips is 0.5~mag.

During recovery ($\mathrm{MJD} > 58800$, avoiding the minimum, where only the brighter $g$ points are detected), six ZTF $g$ exposures fall within 3.6~hr of a ZTF $r$ exposure on four nights (the pairs are 8--66~min apart). Fitting $\Delta g = k_g\,\Delta r$ to the nightly means by orthogonal-distance regression gives $\tau_g/\tau_r = 1.34 \pm 0.13$ ($\chi^2 = 3.4$ for 3~dof), close to interstellar dust (1.37), and leaving out each night in turn gives 1.18--1.40. The occulter therefore reddens optical light while blocking nearly half as much light at 3.4~$\mu$m as in $r$.

\subsection{Gaia epoch spectra}

\begin{figure*}[t]
\centering
\includegraphics[width=\textwidth]{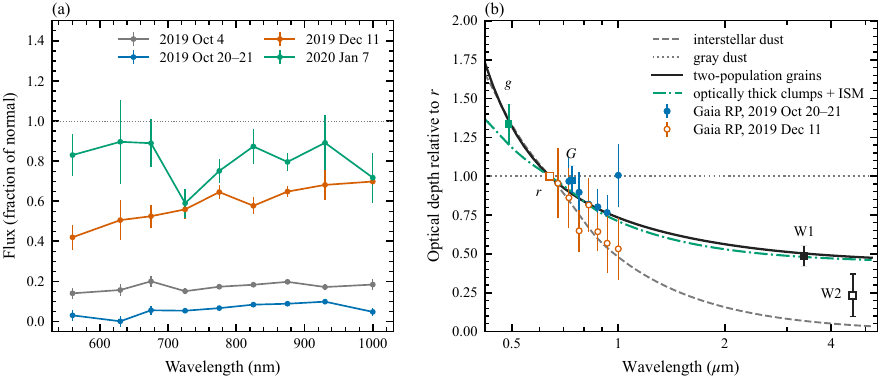}
\caption{Wavelength dependence of the dimming. (a) Gaia DR4 epoch BP/RP spectra across the 10 complete transits in the eclipse, divided by the median of the 114 complete transits outside it and combined by date (four on October~4, three on October~20--21, two on December~11, and one on January~7). (b) Optical depth relative to ZTF $r$. Filled squares: $g$ from the four recovery nights (ODR fit), $G$ from the light-curve fit, and W1 from the weighted NEOWISE visit mean compared directly with ZTF. Open squares mark $r$ and the weighted W2 consistency check. Circles: Gaia RP optical depths at minimum and on December~11, scaled to the two-population model at 675~nm. Curves: interstellar dust \citep[$R_V = 3.1$,][]{Cardelli1989}, gray dust, the two-population grain model, and the 1-parameter model of optically thick clumps plus interstellar-like dust.}
\label{fig:color}
\end{figure*}

Of the 130 Gaia DR4 transits, 124 have complete 60-sample BP and RP spectra: 10 fall in the eclipse (four during ingress on October~4, three at minimum on October~20--21, two on December~11, and one on January~7) and 114 fall outside it. The fourth October~21 transit, in which the flux doubled, lacks a complete 60-sample spectrum. We divided each transit in the eclipse by the median of the 114 spectra outside it, summed into wavelength bins using the DR4 dispersion relation in GaiaXPy, and combined transits by date (Figure~\ref{fig:color}a).

Fractional flux uncertainties reach about 40~per~cent near minimum, so we fitted $T(\lambda) = \exp[-c\,(\lambda / 675\,\mathrm{nm})^{-\alpha}]$ in flux space over 650--1040~nm rather than a linearized $\tau = -\ln T$. At minimum, the seven RP bins give $\alpha = 0.51 \pm 0.24$ ($\chi^2 = 7.95$ for 5~dof). Interstellar dust with $R_V = 3.1$ \citep{Cardelli1989} predicts $\alpha = 1.70$, which those bins reject at $5.1\sigma$ ($4.1\sigma$ after rescaling the errors for $\chi^2/\nu = 1.59$), while pure gray dust ($\alpha = 0$) is disfavored by $\Delta\chi^2 = 5.0$.

That rejection is sensitive to the red-edge 960--1040~nm bin, where RP throughput falls steeply (Figure~\ref{fig:color}b). Without that bin the fit improves to $\chi^2 = 0.67$ (4~dof), the slope steepens to $\alpha = 0.87 \pm 0.28$, and the rejection of interstellar dust falls to $3.3\sigma$. Adding the two BP bins (520--660~nm) gives $\alpha = 0.66 \pm 0.21$ with all nine bins and $0.97 \pm 0.25$ without the red-edge bin. The fits also take the 50~nm bins as independent, which ignores covariance from the Gaia RP line-spread function and background subtraction, so the Gaia spectra support non-interstellar extinction at minimum at the $3\text{--}4\sigma$ level, and correlated bins could move that significance in either direction. The stronger rejection comes from the 3.4~$\mu$m NEOWISE depth above, which this covariance does not affect. During ingress on October~4 the slope is $\alpha = 0.22 \pm 0.19$, nearly gray, as expected when an opaque edge partially covers the stellar disk, and on December~11 it steepens to $\alpha = 1.33 \pm 0.56$, a $1\sigma$ hint of more small dust farther behind the edge.

\subsection{Foreground extinction and the infrared spectrum}
\label{sec:extinction}

\begin{figure*}[t]
\centering
\includegraphics[width=0.49\textwidth]{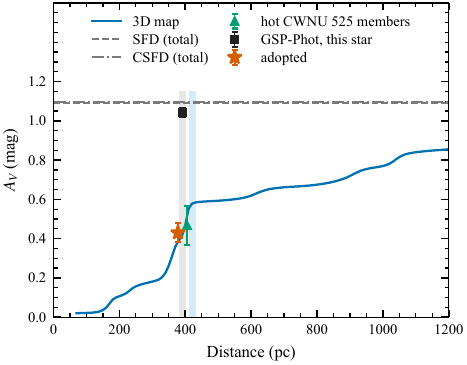}\hfill
\includegraphics[width=0.49\textwidth]{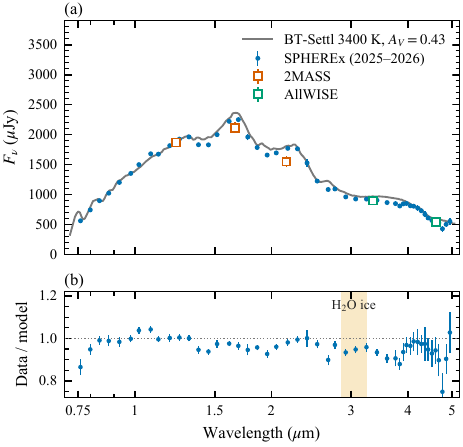}
\caption{Foreground extinction and the infrared spectrum. Left: foreground extinction toward the star. The line is the cumulative $A_V$ from the \citet{Edenhofer2024} 3D dust map along the sightline. Vertical bands mark the Gaia DR3 (gray) and DR4 (light blue) $1\sigma$ distance ranges, on either side of the dust cloud at 350--410~pc. Points mark the adopted value at the DR3 distance, seven hot members of CWNU~525 within $1^\circ$, and Gaia GSP-Phot for this star (biased high for M dwarfs). Horizontal lines give the total Galactic column from SFD and CSFD. Right: SPHEREx 0.75--5~$\mu$m spectrum of the star in 2025--2026, after the eclipse. (a) Binned SPHEREx fluxes compared with archival 2MASS and AllWISE photometry and the BT-Settl photosphere ($3400$~K, $\log g = 4.9$, reddened by $A_V = 0.43$). (b) Ratio of the SPHEREx flux to the photosphere model, with the 3.0~$\mu$m water-ice region shaded. The spectrum shows no infrared excess and no ice band.}
\label{fig:extinction}
\end{figure*}

Foreground dust attenuates the star by the same factor inside and outside eclipse, so it cancels in monochromatic depth ratios and can alter broad-band ratios only by shifting effective wavelengths. We measured $A_V$ in two independent ways (Figure~\ref{fig:extinction}). The 3D dust map of \citet{Edenhofer2024}, queried with \texttt{dustmaps} \citep{Green2018} and converted with the extinction curve of \citet{Zhang2023}, gives $A_V = 0.42 \pm 0.05$ at the DR3 distance (392~pc). Seven hot ($T_{\rm eff} > 6000$~K) members of the candidate cluster CWNU~525 \citep{He2022} within $1^\circ$ give $A_V = 0.47 \pm 0.10$, yielding a weighted mean of $A_V = 0.43 \pm 0.05$, where the error is the formal one at that distance. The 3D map reveals a foreground dust cloud right at the star's distance, where $A_V$ rises steeply from 0.2 to 0.6 between 350 and 410~pc. At the Gaia DR4 distance ($421 \pm 11$~pc), the map places the star just behind that cloud at $A_V = 0.55\text{--}0.58$ over the $1\sigma$ range of distance, still half the total Galactic column \citep[1.09 and 1.10 from][]{Schlegel1998,Chiang2023}. The star's extinction therefore depends on which side of the cloud it lies, on structure in the cloud finer than the map resolves, and on how well cluster stars up to $1^\circ$ away trace its sightline, and the formal error includes none of these. We treat $A_V = 0.43$ and 0.58 as alternatives and carry both through the stellar properties.

We integrated the fitted occulter extinction curve (Section~\ref{sec:grains}) across the real ZTF, Gaia, and WISE filter responses weighted by the star's Gaia BP/RP and BT-Settl spectrum with and without foreground dust. Removing $A_V = 0.43$ changes the depth ratios by 0.004 in $g$, 0.009 in $G$, and 0.001 in W1. Even at the DR4-distance value $A_V = 0.58$, the shifts remain $\le 0.012$, about a tenth of the measurement errors.

SPHEREx \citep{Crill2020} observed the star 405 times between 2025 July and 2026 August from 0.75 to 5~$\mu$m (Figure~\ref{fig:extinction}, right). With $A_V = 0.43$ fixed, the binned spectrum matches a solar-metallicity BT-Settl CIFIST photosphere \citep{Allard2012,Baraffe2015} of $T_{\rm eff} = 3400$~K and $\log g = 4.9$ to about 5~per~cent ($\chi^2 = 75$ for 48 bins with a 2~per~cent model error floor). It shows no infrared excess, is constant across visits (1.8~per~cent scatter), and shows no 3.0~$\mu$m water-ice absorption ($0.009 \pm 0.011$ depth). Fixing $A_V = 0.58$ gives a worse fit ($\chi^2 = 101$, at 3480~K and $\log g = 5.1$), and leaving $A_V$ free moves the fit to 3310~K, $\log g = 4.4$, and $A_V = 0.17$ ($\chi^2 = 52$). That tension with the 3D dust map suggests either patchiness in the 350--410~pc dust cloud or model systematics in M-dwarf molecular bands. With the extinction left free, the star still lies 1.1~mag above the main sequence in $G$ and 1.0~mag in $K_s$, so the overluminosity does not depend on the extinction adopted. Its Stefan--Boltzmann radius in that fit, $0.50\,R_\odot$, is 11~per~cent larger than the fiducial $0.45\,R_\odot$, and every speed derived from the crossing time rises in proportion, to 5.4~km~s$^{-1}$ at the best fit, as for the pre-main-sequence radius of Section~\ref{sec:hill}.

\section{A model of the occulter}
\label{sec:model}

\subsection{Light-curve fit}

We fitted the Gaia $G$, ZTF $r$, ATLAS $o$ and $c$, and NEOWISE W1 light curves jointly with a smooth occulter model. It has a sharp leading edge followed by an optical depth that falls off along the star's path as a generalized Gaussian, $\tau(s) = \tau_0 \exp[-(s/L)^\beta]$ \citep[the `dust sheet' model of][]{Rappaport2019}, where $s$ is the distance behind the edge, measured in the fit as travel time (the distance is $v_\perp$ times that time for an edge perpendicular to its motion). The model integrates transmission across a limb-darkened stellar disk ($R_\star = 0.45\,R_\odot$, linear $u = 0.6$), with the crossing time $w$ as a free parameter. Each band has a constant optical-depth scale relative to $r$, with ATLAS $o$ tied to $G$ and $c$ to $r$, plus per-survey extra scatter terms and free ATLAS out-of-eclipse fluxes and baseline levels. We also fitted a two-component profile, the sum of two such terms. The prior on $w$ excludes crossing times whose orbit would have repeated the eclipse within our photometry (Section~\ref{sec:recurrence}), and every other parameter has a flat prior (Appendix~\ref{app:corner}).

We sampled the posterior with \texttt{emcee} \citep{ForemanMackey2013}, using 64 walkers for 36,000 steps, more than 100 times the longest autocorrelation time, and discarding the first half. As an independent check we sampled both profiles with the nested sampler \texttt{dynesty} \citep{Speagle2020,Koposov2024}. The two samplers give the same one-component posterior (Appendix~\ref{app:corner}).

Neither comparison prefers one profile. The Bayesian information criterion favors one component by $\Delta\mathrm{BIC} = 3.6$, and the \texttt{dynesty} evidence of the two-component profile changes by up to 4 between runs with different random seeds, so the log Bayes factor for two components over one ranges from $-2.8$ to $+1.1$ and we do not assign the profiles probabilities. They describe the leading edge alike: with two components the posterior gives $w = 35^{+8}_{-9}$~hr and $v_\perp = 4.9^{+1.7}_{-0.9}$~km~s$^{-1}$, against $w = 34^{+8}_{-10}$~hr and $v_\perp = 5.1^{+2.0}_{-1.0}$~km~s$^{-1}$ for one. All other posterior medians and 16--84~per~cent credible intervals in this paper come from the one-component \texttt{emcee} run (Table~\ref{tab:summary}), as does the profile likelihood below. The upper limit on the crossing time comes from that profile likelihood, and the lower limit from the prior.

\begin{figure*}[t]
\centering
\includegraphics[width=\textwidth]{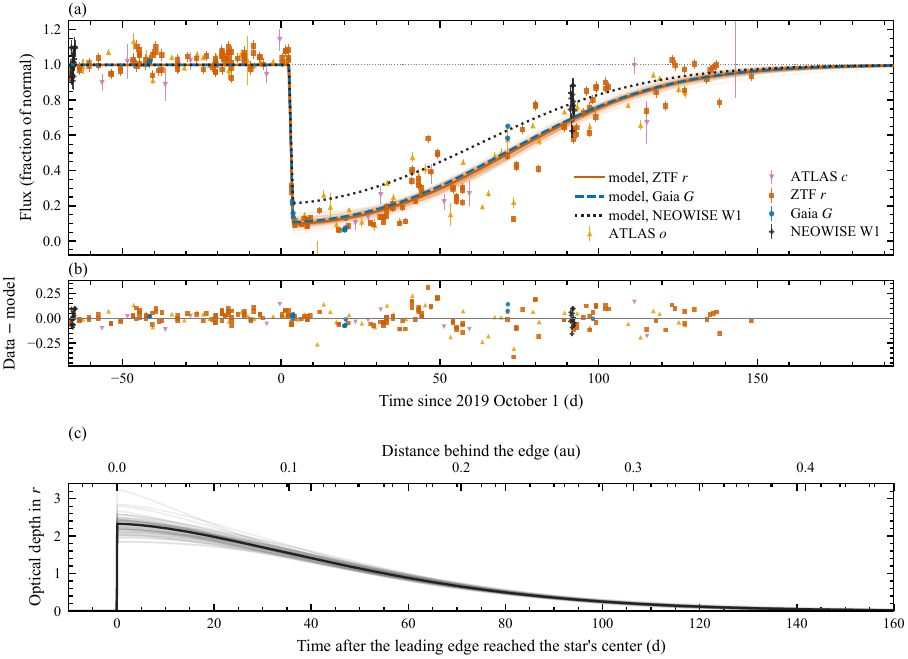}
\caption{The occulter fit. (a) The five light curves, with ATLAS fluxes converted using the fitted out-of-eclipse fluxes and baseline levels. Curves show the maximum-likelihood model in $r$, $G$, and W1, plus 60 posterior draws in $r$. (b) Data minus maximum-likelihood model. Recovery substructure in late November (days 55--63) and on December~13 (day 73) is absorbed into extra scatter. (c) Optical depth in $r$ behind the leading edge, with the top axis converted to distance at the maximum-likelihood transverse speed of 4.9~km~s$^{-1}$.}
\label{fig:toymodel}
\end{figure*}

The smooth profile captures the overall envelope of all five light curves (Figure~\ref{fig:toymodel}), though forcing $\tau(s)$ to peak at $s = 0$ compromises between the October~5--13 plateau (9--17~per~cent) and the deeper October~19--21 minimum (6.1--6.3~per~cent), yielding an edge optical depth of $\tau_0 = 2.29^{+0.27}_{-0.21}$ and a best-fit crossing time of 36~hr. Relative to $r$, the fitted optical depth in Gaia $G$ is $0.97 \pm 0.09$. In NEOWISE W1 the fit gives $k_{\rm W1} = 0.66 \pm 0.08$, higher than the direct ratio ($0.49 \pm 0.07$, Section~\ref{sec:color}), because at the one NEOWISE epoch the smooth profile underpredicts the ZTF $r$ dimming ($0.41$ against $0.50\text{--}0.60$~mag). We therefore use the direct ratio for the dust analysis below.

Seven exposures over 13.4~hr on October~4 (three in ZTF $r$ and four in Gaia $G$) resolve the ingress drop from 31 to 13.5~per~cent, yet the joint fit sets only an upper limit on the crossing time. The model has one extra-scatter term per survey for the whole 260~d window, and the recovery substructure inflates it to 6.9~per~cent of the star's flux in $G$ and 10.6~per~cent in $r$, about 25 times Gaia's precision at ingress, which flattens the profile likelihood for crossings shorter than 17~hr ($\Delta\ln L = -1.8$ to $-4.3$). A sharp-edge fit to the ingress window alone (MJD~58758--58765) disfavors $w < 20$~hr by $\Delta\chi^2 > 300$, or 48 with the errors rescaled to $\chi^2/\nu = 1$. Even its best fit ($w = 42$~hr) leaves $\chi^2 = 88$ for 16 points, because the optical depth keeps rising behind the edge, which a step cannot follow. We therefore take the observed duration of the drop as an upper limit on the stellar crossing time $w$ (and a lower limit on $v_\perp$).

We quote the upper limit on $w$ from the joint profile likelihood, computed without the prior on $w$ by maximizing the likelihood over the other 15 parameters at each fixed $w$ (it peaks near 36--39~hr). It gives $w < 44$~hr at 84~per~cent and $w < 49$~hr at 95~per~cent (one-sided, $\Delta\ln L = 0.5$ and 1.35). These levels are nominal, as are the limits on the speed and the orbit that follow from them: the thresholds assume independent Gaussian residuals, whereas the smooth profile leaves the recovery substructure in the residuals. The lower limit, $w > 13.6$~hr, is the edge of the prior on $w$ (Section~\ref{sec:recurrence}).

For a perpendicular, sharp edge crossing a $0.45\,R_\odot$ star, these limits imply a transverse speed of {\relpenalty=200 $v_\perp > 3.9$~km~s$^{-1}$} (84~per~cent) or {\relpenalty=200 $> 3.5$~km~s$^{-1}$} (95~per~cent), the prior caps it at 12.8~km~s$^{-1}$, and the best fit gives 4.9~km~s$^{-1}$. An edge tilted relative to its velocity lengthens the crossing, so for a sharp edge the true speed can only be higher. A leading edge of finite width also lengthens the drop, so we quote these limits for the sharp-edge model only. At the best-fit speed, half the smooth dust column lies within 0.09~au of the edge, $\tau_r$ falls below 0.1 at 0.35~au, and the 2020 dips, if they move with the edge (Section~\ref{sec:event}), extend dusty material to 1.12~au behind it. The last two lengths become 0.28 and 0.90~au at the 84~per~cent lower limit on the speed, and 0.91 and 2.9~au at the fastest speed that the prior allows.

\subsection{The absence of a second eclipse}
\label{sec:recurrence}

The light curves cannot exclude a fast edge, but the photometric record can, if the occulter orbits the star. On a circular orbit the crossing time fixes the period, provided that the edge keeps its place in the occulter and so crosses the star at the companion's orbital speed: $v_\perp = 2R_\star/w$ and $P = 2\pi G (M_\star + m) / v_\perp^3$ for a companion of mass $m$. We take $m \ll M_\star$ here, and Section~\ref{sec:hill} gives the dependence on $m$. For each of 6000 logarithmically spaced trial periods from 0.5 to 400~yr (steps of 0.11~per~cent), we placed the maximum-likelihood profile at every recurrence $t_0 + nP$ inside the 2009--2026 record, and excluded the period if a recurrence predicted less than 70~per~cent of normal flux on at least two nights when the star was observed above 80~per~cent of normal and more than $3\sigma$ above the prediction. The test therefore rests on nights when the star was detected near its normal brightness: a recurrence too faint for a survey to detect leaves nights without data and excludes nothing. It uses the Pan-STARRS1, Gaia, ZTF, ATLAS, NEOWISE, and SPHEREx photometry, with the optical depth scaled by the measured ratios in $g$ and $G$, and by the unweighted 3.4~$\mu$m ratio, 0.51, in every band redder than $G$.

Every period below 6.4~yr is excluded and every period above 9.3~yr is allowed. The boundaries do not depend on the grid: computed directly from the intervals of period that each night excludes, no period below 6.36~yr is allowed, and a grid four times finer moves the window edges by at most 2.8~d. Periods from 0.05 to 0.5~yr fail the same test. Between 6.4 and 9.3~yr five narrow windows remain, in which the previous eclipse falls in the sparsely sampled Pan-STARRS1 years and the next one after our ZTF and ATLAS photometry ends in 2025 November. For the fiducial $0.5\,M_\odot$ host and a companion of negligible mass, $P > 6.4$~yr requires $v_\perp < 12.8$~km~s$^{-1}$ and $w > 13.6$~hr. We used the crossing times whose periods are allowed as the prior on $w$, flat in $\ln w$. The prior gives an excluded period no weight at all, so the posterior intervals are conditional on the two-night, $3\sigma$ rule above, and Section~\ref{sec:hill} gives the limits without it. The lower limit on $w$ also holds for an edge that is tilted from its direction of motion or that crosses away from conjunction, since both cross more slowly than the orbital speed implies. The five windows hold only for a perpendicular edge that crosses at conjunction. They cover $w = 13.6\text{--}15.5$~hr, where the profile likelihood already lies 1.8 below its maximum in $\ln L$ (Section~\ref{sec:model}).

The prior assumes that the eclipse recurs on every orbit with the depth and duration that it had in 2019, on a circular orbit around the fiducial host, and that the leading edge moves with the companion. A period survives if its other eclipses fall where the record is sparse, as before 2014, or has ended, but an eclipse this long is hard to hide later: between 2018 and 2025 the longest gaps between observed nights last 58--78~d, shorter than the 90~d that the fitted eclipse spends below 70~per~cent of normal. If the edge drifts through the occulter, as a clump inside a disk does (Section~\ref{sec:hill}), the limits on $w$ and $v_\perp$ shift with that drift, while the limits on the period, which come from the timing of a recurrence alone, do not.

Three variations show how far these limits depend on the choices above. With the measured infrared ratio at each wavelength, with all the ratios lowered by $2\sigma$, or without the infrared bands at all, every period below 6.4~yr is still excluded, because the optical data set that limit. A weaker recurrence relaxes it: if the dust returned with half or a quarter of its 2019 optical depth (a minimum of 31 or 56~per~cent of normal), or for half as long, the shortest allowed period falls to 4.4~yr ($v_\perp < 14.4$~km~s$^{-1}$), a recurrence a quarter as long lowers it to 3.4~yr, and one that stays above 70~per~cent of normal is not tested at all. Changing the profile matters little: with any of its parameters moved to the 16th or 84th percentile of its posterior, with the two-component profile, or with the profile refitted at each crossing time from 13.6 to 52~hr, the shortest allowed period stays between 6.34 and 6.38~yr and the window edges move by at most 8.3~d. The limits still describe a recurrence that follows the smooth profile, and the 2019 eclipse had structure that a recurrence need not repeat.

\subsection{Dust opacity models}
\label{sec:grains}

We tested three opacity models against the three direct depth ratios relative to $r$: {\relpenalty=200 $\tau_g/\tau_r = 1.34 \pm 0.13$}, {\relpenalty=200 $\tau_G/\tau_r = 0.97 \pm 0.09$} (from the light-curve fit), and {\relpenalty=200 $\tau_{\rm W1}/\tau_r = 0.49 \pm 0.07$}, keeping {\relpenalty=200 $\tau_{\rm W2}/\tau_r = 0.23 \pm 0.14$} and the Gaia RP slope as checks (Figure~\ref{fig:color}b). The fits treat the ratios as independent and as measurements of one extinction curve. Both are approximations: the $g$ and W1 ratios share three $r$ exposures, and the ratios come from different epochs, between which the Gaia slope changed (Section~\ref{sec:color}), so the $\chi^2$ values and uncertainties below are approximate. The result does not hinge on either: without $\tau_G/\tau_r$ the clump fit below gives $f_{\rm gray} = 0.43 \pm 0.07$, and with only the $g$, $r$, and W1 exposures taken within 23~min of one another on MJD~58849 it gives $f_{\rm gray} = 0.39 \pm 0.15$.

For Mie models we computed far-field extinction efficiencies for silicate spheres ($m = 1.7 + 0.03i$) with $dn/da \propto a^{-q}$ starting at $a_{\rm min} = 0.005\,\mu$m, at the effective wavelengths of the bands for a star this red (0.49, 0.64, 0.74, 3.35, and 4.6~$\mu$m for $g$, $r$, $G$, W1, and W2). Integrating the best two-population curve over the filter responses and the star's spectrum (Section~\ref{sec:extinction}) changes the ratios by at most 0.02. Each fit minimizes $\chi^2$ summed over the three ratios on a grid of its parameters.

\begin{enumerate}
\item \textit{Two-population grain distribution} ($\chi^2 = 1.2$, 1~dof): small grains redden the optical while large gray grains supply 40~per~cent (30--55~per~cent) of the $r$-band extinction. Both populations follow $dn/da \propto a^{-3.5}$, the small grains from 0.005~$\mu$m up to a fitted cutoff $a_s$ and the large grains from $a_L$ to $10\,a_L$, with $a_L = 3$, 10, or 30~$\mu$m (the quoted fit has 30~$\mu$m). Neither cutoff is bounded by the data: $a_s$ is unconstrained across the 0.05--1.0~$\mu$m search grid at $1\sigma$, the three values of $a_L$ fit equally well ($\Delta\chi^2 = 0.2$), and 3~$\mu$m is the smallest size considered, not a lower bound. This model predicts $\tau_{\rm W2}/\tau_r = 0.48$ and a Gaia RP slope of $\alpha = 0.71$, consistent with the measurements within $1.8\sigma$. If the large grains are as big as $\sim 100\,\mu$m, forward-scattered optical light re-entering the beam would alter the far-field Mie prediction (Section~\ref{sec:origin}).
\item \textit{Optically thick clumps covering part of the star, plus interstellar-like dust} ($\chi^2 = 1.8$, 2~dof): unresolved optically thick rings or clumps block a fraction $C$ of the star's light at every wavelength while dust with the $R_V = 3.1$ interstellar law attenuates the remainder, with no scattered light returned to the beam, giving $\tau(\lambda)/\tau_r = f_{\rm gray} + (1 - f_{\rm gray})(A_\lambda/A_r)_{\rm ISM}$ with $f_{\rm gray} = 0.44 \pm 0.07$. It predicts $\tau_{\rm W2}/\tau_r = 0.46$ and $\alpha = 0.78$, matching the Gaia RP minimum spectrum as well as the two-population fit does ($\chi^2 = 8.4$ against $7.8$). Keeping $f_{\rm gray}$ constant across epochs requires the covering fraction and the dust column to rise together, from $C = 19$~per~cent and $\tau_{\rm ISM}(r) = 0.27$ at the NEOWISE epoch to $C = 72$~per~cent and $\tau_{\rm ISM}(r) = 1.59$ at minimum. Taking $C$ to be the same in every band holds for clumps spread evenly over the stellar disk. Clumps concentrated at the center or the limb would block different fractions in different bands, because limb darkening weakens toward the infrared.
\item \textit{Single power-law grain distribution} ($\chi^2 = 2.9$, 1~dof): a single distribution ($q = 3.4$, $a_{\rm max} \approx 35\,\mu$m) underpredicts $g/r$ ($1.12$ against $1.34 \pm 0.13$) and is mildly disfavored ($1.6\sigma$), though not ruled out by photometry alone.
\end{enumerate}

The wavelength dependence therefore rules out optically thin dust with the interstellar law of \citet{Wang2019} at $4.9\sigma$, from the 3.4~$\mu$m depth in time-matched exposures (Section~\ref{sec:color}), with $3\text{--}5\sigma$ support from Gaia RP at minimum. It does not break the degeneracy between large grains (3 to 300~$\mu$m in these fits) and optically thick substructure, made of smaller grains, that covers part of the star.

\section{Discussion}
\label{sec:discussion}

\subsection{What the occulter is}

\begin{figure*}[t]
\centering
\includegraphics[width=\textwidth]{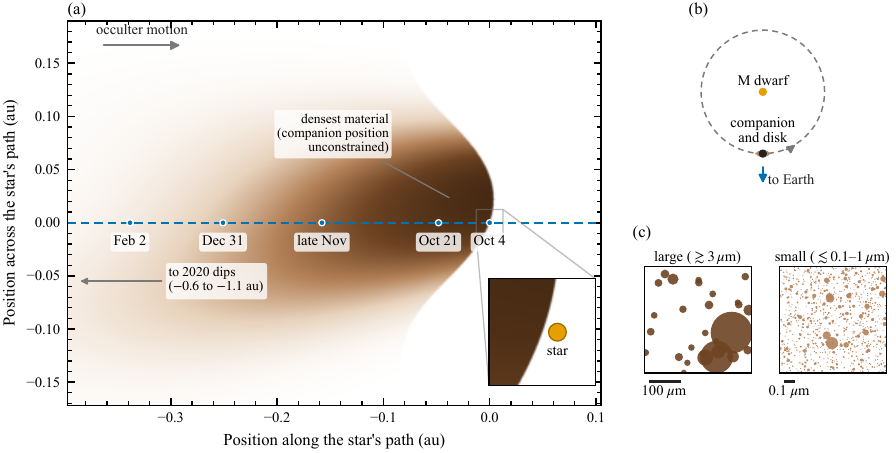}
\caption{A sketch of the maximum-likelihood occulter. (a) The sky plane in the occulter's frame, moving to the right so that the star's path (dashed) runs right to left. On the path the optical depth follows the fitted profile. Off it, the curved rim and the widening behind the densest material are illustrative, and the companion's position along the path is unconstrained (Section~\ref{sec:hill}). The inset enlarges the leading edge by 20 times and shows the $0.45\,R_\odot$ star to scale. Late-November and December~13 substructure is not modeled, and the 2020 dips lie 0.6--1.1~au behind the edge at this speed. (b) Top-down view of the orbit: at the maximum-likelihood speed of 4.9~km~s$^{-1}$, a circular orbit around $0.5\,M_\odot$ has a radius of 19~au (disk enlarged). (c) Illustrative slices (20~per~cent area covered) of representative large ($10\text{--}100\,\mu$m) and small ($0.005\text{--}0.1\,\mu$m) grain populations. Both size cutoffs remain unconstrained across our fit grid.}
\label{fig:diagram}
\end{figure*}

If the transverse speed is a circular orbital speed around a $0.5\,M_\odot$ star, the best fit places the occulter at 19~au with a period of 113~yr. The lower limit on the speed places it within 29~au, with a period below 218~yr, and the absence of a second eclipse places it beyond 2.7~au, with a period above 6.4~yr. These numbers take the mass $m$ of the companion as negligible. At a given speed both $a$ and $P$ grow in proportion to $M + m$, so the limits are $a < 29\,[(M + m)/0.5\,M_\odot]$~au and $P < 218\,[(M + m)/0.5\,M_\odot]$~yr, and an equal-mass, self-obscured companion would double them to 58~au and 436~yr.

A dusty disk or ring system around an unseen companion explains several main features (Figure~\ref{fig:diagram}): the sharp leading edge and the nearly opaque material behind it \citep[the ring model of J1407 also has sharp edges and opaque inner rings,][]{Kenworthy2015a}, the sharp substructure during recovery (late November and December~13) and in 2020, the lack of 1--5~$\mu$m infrared excess in AllWISE and SPHEREx (a disk at about 20~au around an M dwarf is cold), and the combination of optical reddening with gray 3.4~$\mu$m opacity through either large grains \citep[as inferred for $\epsilon$~Aur and ASASSN-24fw,][]{Hoard2010,ForesToribio2025} or optically thick rings mixed with thinner dust.

A major puzzle for a standard symmetric circumsecondary disk is the strong ingress-to-egress asymmetry: a 1--2~d drop to 13~per~cent of normal that deepens to a 94~per~cent minimum, followed by a four-month gradual recovery, a three-month gap, and six months of sparse dips. Unlike $\epsilon$~Aur or ASASSN-24fw, where ingress and egress have comparable durations, this profile resembles a strongly eccentric or warped disk, a dust sheet whose optical depth falls off behind its leading edge \citep[as modeled for EPIC~204376071 by][]{Rappaport2019}, or a disk whose optical depth varies sharply with azimuth. In addition, the 94~per~cent eclipse minimum (6.3~per~cent residual flux in Gaia $G$, $\Delta G = 3.00$~mag) directly limits the brightness of any unobscured companion: at $M_G \ge 12.2\text{--}12.4$, an unobscured main-sequence companion must have mass $\lesssim 0.18\,M_\odot$ \citep{Pecaut2013}. A more massive stellar companion would have to be self-obscured by its own edge-on disk.

Four alternatives are less likely, though the last warrants follow-up.

\textit{An interstellar cloud knot.} Section~\ref{sec:extinction} places a Galactic dust cloud at 350--410~pc, right near the star. An unbound globule crossing the sightline at typical ISM speeds ($\sim 15\text{--}20$~km~s$^{-1}$) would be small: 0.3--0.4~au where $\tau_r > 2$ and 1.0--1.4~au over the whole 121~d eclipse, with an edge at most 0.013--0.017~au wide. It would also need a second cluster of clumps 1.8--4.6~au behind the leading edge. The 3.4~$\mu$m depth excludes an optically thin or uniformly covering cloud of interstellar dust (Section~\ref{sec:color}), but not a knot that is opaque over part of the stellar disk, as in the clump model of Section~\ref{sec:grains}, which needs opaque structure smaller than the star. The compact size and the trailing clumps follow naturally from a bound circumstellar structure, but they do not exclude a cloud.

\textit{A disintegrating body.} A cometary dust tail reproduces a sharp ingress and slow egress, but an optically thick tail spanning 0.4~au exceeds known exocomets by orders of magnitude \citep{Rappaport2018} and fits the discrete December~13 and 2020 dips poorly.

\textit{An inner-disk dipper.} Young stars with inner disks \citep{Cody2014,Ansdell2016} show infrared excesses and frequent recurrent dips, whereas SPHEREx and AllWISE show no excess from 1 to 5~$\mu$m and no confirmed dip occurs outside 2019--2020 (the one candidate is a single ATLAS $c$ night in 2016, Section~\ref{sec:event}).

\textit{A circumbinary disk around an unresolved binary.} Because the star sits about 1~mag above the M-dwarf main sequence (Section~\ref{sec:star}), an equal-mass binary cannot be ruled out. Eclipsing only one component of an equal-mass binary cannot exceed a 50~per~cent drop, so a 94~per~cent eclipse requires an occulter large enough to cover both stars simultaneously, as the circumbinary ring of KH~15D does \citep{Winn2004,Chiang2004}. In V928~Tau, by contrast, the disk eclipsed only one component of the binary \citep{vanDam2020}. In that case the ingress duration would reflect crossing the binary separation rather than $2R_\star$, altering the inferred orbital radius.

\subsection{Disk size, companion mass, and parameter sensitivity}
\label{sec:hill}

For a host star of mass $M$ orbited by a companion of mass $m$ on a circular orbit of radius $a = G(M + m)/v^2$, tides truncate a circumsecondary disk at about $0.4\,r_{\rm H}$ \citep{Martin2011}, where the Hill radius is {\relpenalty=200 $r_{\rm H} = a\,[m / (3(M + m))]^{1/3}$}. If the 2020 dips lie in the same disk and move with its edge (Section~\ref{sec:event}), the 396~d from the leading edge to the last of them span $L = 1.12$~au at the best-fit speed and 0.90~au at the 84~per~cent lower limit on the speed. Fitting that span inside a centered disk of diameter $0.8\,r_{\rm H}$ requires {\relpenalty=200 $m^{1/3}(M + m)^{2/3} \ge 3^{1/3}\,(L/2)\,v^2 / (0.4\,G)$}, which reduces to $m_{\rm min} \propto M^{-2} v^9$ when $m \ll M$. Every mass limit below rests on the association of the 2020 dips with the disk: without them the span ends with the 121~d main eclipse, and $m_{\rm min}$ falls by a factor of 35.

At the fiducial $M = 0.5\,M_\odot$ and $R_\star = 0.45\,R_\odot$, the slowest speed allowed gives $m \ge 0.09\,M_{\rm J}$ (84~per~cent) and the best fit ($a = 19$~au) gives $m \ge 0.66\,M_{\rm J}$, or $0.04\,M_{\rm J}$ if dust fills the entire Hill sphere. Neither the light curves nor the absence of a second eclipse bounds $m$ from above: written as a period, the Hill-radius requirement is {\relpenalty=200 $P \ge 12.3\,(1 + M/m)^{1/3}$~yr} whatever the total mass, already longer than the 6.4~yr that the absence of a second eclipse requires. Keeping the companion below the $80\,M_{\rm J}$ hydrogen-burning limit requires $v < 8.6$~km~s$^{-1}$ ($a > 6.9$~au, $P > 24$~yr), which the leading-edge fit allows but does not require. These thresholds are approximate, because the expression for $r_{\rm H}$ is the low-mass limit and the truncation fraction depends on the mass ratio and on the disk: with the exact distance to the inner Lagrange point, or with a fraction of 0.3 or 0.5 in place of 0.4, the 8.6~km~s$^{-1}$ becomes 8.3, 7.8, or 9.2~km~s$^{-1}$ and the best-fit $m_{\rm min}$ becomes 0.72, 1.6, or $0.34\,M_{\rm J}$.

Three effects push $m_{\rm min}$ upward. First, if the leading edge is the rim of a circular disk crossed on a grazing chord at tilt angle $\theta$, both the orbital speed and the true disk diameter grow by $1/\cos\theta$, so $m_{\rm min}$ scales as $(\cos\theta)^{-12}$ in the test-particle limit: it rises to $3.7\,M_{\rm J}$ at the median random impact parameter ($\theta = 30^\circ$) and reaches the stellar regime at $\theta = 50^\circ$ ($96\,M_{\rm J}$). An edge inside the disk that lies across the motion keeps the fitted speed, so only the diameter grows and $m_{\rm min}$ scales as $(\cos\theta)^{-3}$. Second, if the companion sits near the October~21 minimum rather than at the midpoint of the 396~d span, the disk radius doubles and $m_{\rm min}$ increases nearly eightfold to $5.2\,M_{\rm J}$. Third, if the star is a pre-main-sequence star with $M = 0.3\,M_\odot$ and $R_\star = 0.49\,R_\odot$ (Section~\ref{sec:star}), the best-fit speed rises to $5.3$~km~s$^{-1}$, the orbit shrinks to 9.4~au ($P = 53$~yr), and $m_{\rm min}$ rises to $3.9\,M_{\rm J}$. Eccentricity can move $m_{\rm min}$ either way: at the measured speed, a companion passing periastron needs a mass smaller by $(1+e)^3$ in the test-particle limit (a factor of 3.4 at $e = 0.5$), and one passing apastron needs a larger one. The values quoted here are for a circular orbit.

In the unresolved equal-mass binary alternative (Section~\ref{sec:star}), each star contributes half the luminosity, with a radius of $R_{\rm each} \approx 0.33\,R_\odot$ and a total mass of $M_{\rm tot} \approx 0.6\,M_\odot$. If the edge covers both stars together, as when the line joining them lies along the edge, the best-fit speed falls to $3.6$~km~s$^{-1}$, the circular orbit widens to 41~au ($P = 345$~yr), and $m_{\rm min}$ drops to $0.03\,M_{\rm J}$. If the stars are separated by $d_\perp$ across the edge, the edge must cover both during the 36~hr ingress, and the required speed rises in proportion to $(d_\perp + 2R_{\rm each}) / (2R_{\rm each})$, which shrinks the orbit and raises $m_{\rm min}$ steeply. Both cases neglect the stars' orbital motion during the ingress.

The 2.42~hr drop on 2020 September~26 (Section~\ref{sec:event}), which requires $v_\perp \ge 9.6\text{--}11.6$~km~s$^{-1}$ for a straight opaque edge, adds a constraint of a different kind. The limit takes the occulter to keep its shape and opacity while it crosses: a screen that thickened evenly over the whole stellar disk would give the same drop with no transverse motion, and one band cannot tell the two apart. Unless the drop is such a change, the speed cannot come from a 4.9~km~s$^{-1}$ circular orbit alone. Keplerian motion about the companion can supply the missing 4.7--6.7~km~s$^{-1}$ if it adds to the orbital motion, and the mass that this requires depends on where the clump sits, which the light curve does not tell us. A clump 0.5~au from the companion needs $13\text{--}60\,M_{\rm J}$ (a brown dwarf or low-mass star), while a clump 0.10--0.20~au from a $5.2\,M_{\rm J}$ planet serves as well. An eccentric orbit, or one closer to the star, could supply the speed without internal motion, though a circumsecondary disk must still meet the Hill-radius constraint for that orbit. The gradient therefore does not choose between a planet, a brown dwarf, and a self-obscured low-mass star. It requires internal motion near the companion in a favorable direction, or an orbit faster than the circular fit.

These results rest on the prior from the absence of a second eclipse (Section~\ref{sec:recurrence}), which the light curves themselves do not test. The prior fails if the dust did not return as deep or for as long as in 2019, or if the orbit is eccentric enough that the edge moves faster than on a circular orbit of the same period, and a massive companion relaxes it (to $w > 10.8$~hr for an equal-mass companion). Without the prior, the best fit and the limits from the light curves are unchanged ($w < 44$~hr and $v_\perp > 3.9$~km~s$^{-1}$, hence $a < 29$~au and $P < 218$~yr for $m \ll M$), but the light curves then bound neither the speed from above nor the orbit from below, although a centered disk that includes the 2020 dips still requires $P > 12.3$~yr through its Hill radius. The posterior median of the crossing time falls from 34 to 32~hr and its 16th percentile from 25 to 14~hr, while the other posterior medians move by about a tenth of their uncertainties or less. For the pre-main-sequence host above, the prior gives $w > 17.6$~hr, $v_\perp < 10.8$~km~s$^{-1}$, and $a > 2.3$~au instead.

If the companion sits near the center of the 396~d span, closest approach occurred around 2020 April~19, inside the February~26 to May~2 seasonal gap when ZTF and ATLAS could not observe the star. Part of the apparent gap between the main eclipse and the 2020 dips may therefore be unobserved dust rather than a cleared ring gap, although this midpoint geometry still leaves the stark contrast between the opaque October~2019 leading edge and the transparent February~2020 recovery unexplained.

\subsection{Origin of the dust}
\label{sec:origin}

The observations do not establish how the disk formed, so we briefly note two possibilities. If the star is as young as CWNU~525 (about 13~Myr), the disk could be primordial \citep{Mamajek2012}. If the star is older, the dust must be replenished. A circular disk 1.1~au across with mean optical depth unity in $q = 3.5$ large grains spanning one decade in size ($a_{\rm max} = 10\,a_{\rm min}$) holds about $3.5 \times 10^{23}$ to $3.5 \times 10^{24}$~g of fine dust (0.4 to 4 Ceres masses) as the unconstrained lower size cutoff varies from 3 to 30~$\mu$m. That estimate is lower if the 2020 region consists of sparse rings rather than a filled disk, but because $a_{\rm eff} = \sqrt{a_{\rm min} a_{\rm max}}$ for $q = 3.5$, the total solid mass scales as $a_{\rm max}^{1/2}$. A collisional cascade that extends to 1~mm or 1~cm holds 5.8 or 18 times as much for a 3~$\mu$m lower cutoff, and 1.8 or 5.8 times as much for 30~$\mu$m.

The optical depth estimate is also affected by forward scattering. Large grains diffract light into a cone of half-angle $\theta \approx \lambda / 2a$, which is $1.9^\circ$ at 0.64~$\mu$m for $a_{\rm eff} \approx 10\,\mu$m grains and $0.19^\circ$ for $a_{\rm eff} \approx 95\,\mu$m grains. Where that cone is smaller than the angular half-width of the occulter seen from the star ($0.54^\circ$ for the 0.35~au main eclipse at 19~au, if the dust extends as far across the star's path as along it), grains beside the line of sight scatter back about as much light as the grains in front of the star scatter out of it, and the effective extinction efficiency falls from 2 toward 1 (doubling the implied dust mass). At 3.4~$\mu$m the cone is five times wider and less light is scattered back, so grains much larger than $\sim 30\,\mu$m would dim W1 relatively more than the optical, which our far-field Mie fit in Section~\ref{sec:grains} does not include.

Collisions or tidal disruptions of moons of a giant planet that are destabilized during planet--planet scattering can release about a Ceres mass of debris \citep{Mustill2024}, analogous to impact models for Saturn's rings \citep{Teodoro2023}. A collisional cascade among the fragments would then resupply small grains, as modeled for swarms of irregular satellites around planets \citep{Kennedy2011}.

\subsection{Comparison with similar systems}

ASASSN-24fw is the closest analog: both are M or F stars with months-long eclipses deeper than 90~per~cent and proposed companions near 15--19~au \citep{Zakamska2026}. Gaia DR4 420785642573832576 is the second M dwarf whose eclipse has been modeled as a disk around a companion, after the 1-day eclipse of EPIC~204376071 \citep{Rappaport2019}. Unlike ASASSN-24fw, which dimmed nearly achromatically across the optical \citep{ForesToribio2025}, this eclipse is reddened in the optical ($\tau_g/\tau_r = 1.34 \pm 0.13$) while remaining nearly half as deep at 3.4~$\mu$m ($\tau_{\rm W1}/\tau_r = 0.49 \pm 0.07$). Although Gaia17bpp \citep{Tzanidakis2023} and Gaia21bcv \citep{Hodapp2024} also have NEOWISE coverage during dimming, we know of no other eclipse with optical and 3.4~$\mu$m photometry taken within minutes of each other alongside epoch BP/RP spectrophotometry.

\subsection{Age}
\label{sec:age}

\citet{He2022} list the star as a member of the candidate cluster CWNU~525 (isochrone age about 13~Myr), and the star sits 0.8--1.4~mag above the main sequence in $G$ (Section~\ref{sec:star}). Both clues are inconclusive: CWNU~525 is unconfirmed, the star's proper motion lies $1.3\sigma$ from the cluster mean, an unresolved binary produces the same overluminosity, and we detect no infrared excess and no H$\alpha$ emission at Gaia BP/RP resolution. Optical spectroscopy targeting Li~\textsc{i}~6708~\AA\ absorption and narrow H$\alpha$ emission will settle the age.

\subsection{Follow-up tests}
\label{sec:tests}

Because the star is faint ($G = 17.8$, $K_s = 14.1$) and distant (421~pc), several standard follow-up paths have sharp sensitivity limits that constrain what can be tested:
\begin{itemize}
\item \textit{Optical spectroscopy.} A medium-resolution spectrum on an 8--10~m telescope can measure lithium absorption, H$\alpha$ emission, and surface gravity to determine youth, and multi-epoch spectra can test for an unresolved stellar binary or a massive brown-dwarf companion ($K \approx 0.69\text{--}2.2$~km~s$^{-1}$ for $80\text{--}300\,M_{\rm J}$ at 19~au). The eclipse times the dust and not the companion, which can sit anywhere inside its disk: a disk of radius $0.4\,r_{\rm H}$ that holds the whole span from the leading edge to the last 2020 dip puts the companion's inferior conjunction between 2018.2 and 2022.4 for $80\,M_{\rm J}$ at 19~au, and between 2016.7 and 2023.9 for $0.3\,M_\odot$. The forecasts below take the middle of that span, 2020.3, and give their range over those dates. The radial acceleration is then near its maximum (36--152~m~s$^{-1}$~yr$^{-1}$ in 2026 for $80\text{--}300\,M_{\rm J}$). Detecting a $1.6\text{--}10\,M_{\rm J}$ planet by radial velocity ($K \approx 15\text{--}92$~m~s$^{-1}$) is not feasible at $R = 18.3$.
\item \textit{Gaia DR5 astrometry and photometry.} If the companion crossed the line of sight near 2020, its pull on the host star is mostly radial, which suppresses the acceleration in the sky plane. At 19~au and 421~pc, a $0.3\,M_\odot$ companion changes the proper motion by only $0.026$~mas~yr$^{-1}$ between Gaia DR3 and DR4, below the measured $0.05 \pm 0.08$~mas~yr$^{-1}$ difference. A fit to the 1047 DR4 epoch along-scan positions finds no acceleration ($\Delta\chi^2 = 1.6$ for two added parameters) and no orbital signal. To set mass limits we injected circular orbits of a dark companion around a $0.5\,M_\odot$ star into those positions, over periods from 0.15 to 300~yr and masses from 0.3 to $3000\,M_{\rm J}$ at random orientations and phases, and excluded a mass when a fit statistic as small as the observed one would arise less than 5~per~cent of the time. The limits exclude dark companions above $\sim 30\text{--}110\,M_{\rm J}$ only at $a \approx 2.7\text{--}6$~au, where the Hill-radius limit already requires a stellar-mass companion, and set no limit at 19~au. An edge-on orbit with conjunction in 2020 April gives the same result. The POSS plates measure the mean proper motion over 1952--1995 only to $\pm 2$~mas~yr$^{-1}$ (Appendix~\ref{app:poss}), far too coarse to detect such a change. Gaia DR5 (not before the end of 2030) covers the full 10.5~yr mission (2014.6--2025.0), so its mean epoch ($\sim 2019.8$) lies only 2.5~yr after DR4 and right at conjunction. At 19~au, DR4--DR5 proper-motion differences are only $0.003\text{--}0.005$~mas~yr$^{-1}$ for $50\text{--}80\,M_{\rm J}$ and $0.023$~mas~yr$^{-1}$ for $0.3\,M_\odot$, below DR5 sensitivity, unless the conjunction fell late in the range above, where a $0.3\,M_\odot$ companion reaches 0.07~mas~yr$^{-1}$. Such comparisons reach 0.05~mas~yr$^{-1}$ only for shorter orbits ($P \lesssim 40$~yr for $80\,M_{\rm J}$, or $P \lesssim 65$~yr for $0.3\,M_\odot$). A fit to the DR5 epoch astrometry is also sensitive to the curvature of the orbit, which leaves 0.01~mas ($80\,M_{\rm J}$) to 0.05~mas ($0.3\,M_\odot$) at the ends of the 10.5~yr baseline at 19~au, so its reach depends on the DR5 epoch errors and scan geometry. Gaia DR5 will also supply space-based epoch photometry and BP/RP spectra from 2020 January through 2025 January, covering the end of egress, the 2020 May--November dips, and potentially the February--May 2020 ground-based seasonal gap.
\item \textit{Direct imaging.} At 421~pc, the best-fit orbit of 19~au subtends at most 44~mas at quadrature and the widest orbit allowed (29~au) at most 68~mas, for the fiducial star and a companion of negligible mass. An equal-mass, self-obscured companion doubles both, and the unresolved-binary host of Section~\ref{sec:hill} has a best-fit orbit of 41~au (99~mas). A companion that passed in front of the star within the conjunction dates above lies only 9--29~mas from it in 2026, inside the $41\text{--}45$~mas $H/K$ diffraction limit of 8--10~m telescopes, and the star is too faint for natural-guide-star adaptive optics. Direct imaging of a substellar companion will require ELT-class apertures, though high-resolution imaging can rule out a wider stellar companion.
\item \textit{Archival plates and future monitoring.} At $B \approx 20.5$, the star is far fainter than ASASSN-24fw ($V = 12.90$, \citealt{ForesToribio2025}) and below Harvard/DASCH plate limits. It is at its normal brightness, to within 0.4~mag, on all five POSS-I and POSS-II plates that cover it, taken on four nights in 1952 and 1990--1995 (Appendix~\ref{app:poss}). These nights exclude 3.6~per~cent of the allowed periods (in $\log P$) without changing the dates below. For a low-mass companion, the fit and the absence of a second eclipse place a circular orbit's period between 6.4 and 218~yr. Periods in the five windows below 9.3~yr would bring the next eclipse between 2026.1 and 2029.1, which ZTF, ATLAS, and Rubin/LSST monitoring can test. The two earliest windows fall in 2026 (2026.12--2026.33 and 2026.60--2026.71), between and just after the SPHEREx visits, so ground-based photometry taken in 2026 can test them. The best-fit period of 113~yr puts the next eclipse near 2133.
\end{itemize}

\section{Summary}
\label{sec:summary}

\begin{enumerate}
\item In 2019 October the M dwarf Gaia DR4 420785642573832576 ($G = 17.8$, 421~pc) fell to 28--31~per~cent of its normal brightness within a day and to 13.5~per~cent 13~hr later, reached minimum (6.1--6.3~per~cent) on October~18--21, 15--17~d after ingress, and recovered over four months. Gaia, ZTF, ATLAS, and NEOWISE recorded the eclipse independently, and no comparable dip occurs in 16~yr of photometry.
\item Recovery substructure includes a late-November dip and a sharp 1-day occultation to 13~per~cent of normal on 2019 December~13 (ZTF and ATLAS), followed by 11 nights of brief dips down to 39~per~cent between 2020 May and November (0.60--1.12~au behind the leading edge in the best fit, if they move with it). The eight ZTF nights among them show the same dimming in the ZTF difference images, and ATLAS difference images confirm five of its six nights. A 2.42~hr flux drop on 2020 September~26 requires $v_\perp \ge 9.6\text{--}11.6$~km~s$^{-1}$ for a rigid, straight opaque edge across a $0.45\,R_\odot$ star, in nominal $3.7\text{--}5.0\sigma$ tension with a 4.9~km~s$^{-1}$ circular orbit.
\item Direct comparison of contemporaneous ZTF and NEOWISE data ($\tau_g/\tau_r = 1.34 \pm 0.13$, $\tau_{\rm W1}/\tau_r = 0.49 \pm 0.07$, $\tau_{\rm W2}/\tau_r = 0.23 \pm 0.14$) rules out optically thin interstellar dust at $4.9\sigma$ in exposures matched within 3.6~hr. Flux-space fits to 10 complete Gaia DR4 epoch BP/RP spectra also support non-interstellar dust at minimum ($\alpha = 0.51 \pm 0.24$, or $0.87 \pm 0.28$ without the noisy 960--1040~nm edge bin). The colors are matched by either small grains that redden the optical plus large gray grains (3 to 300~$\mu$m in the fits, size cutoffs unconstrained) or optically thick clumps covering part of the star ($f_{\rm gray} = 0.44 \pm 0.07$) plus interstellar-like dust.
\item A smooth occulter with a sharp leading edge fits the five light curves. The profile likelihood gives only a nominal upper limit on the crossing time, $w < 44$~hr, so $v_\perp > 3.9$~km~s$^{-1}$ for a $0.45\,R_\odot$ star, and a circular orbit with a total mass of $0.5\,M_\odot$ lies within 29~au (best fit: 4.9~km~s$^{-1}$ and 19~au). If the eclipse recurs with the depth and duration that it had in 2019, the 2009--2026 record puts that orbit beyond 2.7~au ($P > 6.4$~yr, $v_\perp < 12.8$~km~s$^{-1}$). A massive companion widens the orbit limits in proportion to the total mass.
\item A dusty disk or ring system around an unseen companion is a leading explanation, though the sharp 100:1 ingress-to-egress asymmetry and rapid 2020 September~26 drop challenge a simple symmetric circular-orbit disk. The 94~per~cent minimum limits any unobscured companion to $\lesssim 0.18\,M_\odot$, the star's $\sim 1$~mag overluminosity permits a young pre-main-sequence host ($M \approx 0.3\,M_\odot$) or an unresolved binary, and the Hill-radius mass limit is highly sensitive to companion placement, grazing chord tilt ($(\cos\theta)^{-12}$), and stellar mass, and holds only if the 2020 dips belong to the disk. Optical spectroscopy (for youth, binarity, and radial acceleration near conjunction) and ZTF, ATLAS, and Rubin monitoring offer the strongest near-term tests, while Gaia DR5 will extend the space-based photometry into 2020--2025 and constrain shorter-period companions.
\end{enumerate}

\begin{acknowledgments}
We thank J.~Xavier Prochaska for providing access to the Claude team through which the Claude model named below was used. This work has made use of data from the European Space Agency (ESA) mission {\it Gaia} (\url{https://www.cosmos.esa.int/gaia}), processed by the {\it Gaia} Data Processing and Analysis Consortium (DPAC, \url{https://www.cosmos.esa.int/web/gaia/dpac/consortium}). Funding for the DPAC has been provided by national institutions, in particular the institutions participating in the {\it Gaia} Multilateral Agreement.

Based on observations obtained with the Samuel Oschin Telescope 48-inch and the 60-inch Telescope at the Palomar Observatory as part of the Zwicky Transient Facility project. ZTF is supported by the National Science Foundation under Grants No.~AST-1440341 and AST-2034437 and a collaboration including current partners Caltech, IPAC, the Oskar Klein Center at Stockholm University, the University of Maryland, University of California, Berkeley, the University of Wisconsin at Milwaukee, University of Warwick, Ruhr University, Cornell University, Northwestern University and Drexel University. Operations are conducted by COO, IPAC, and UW.

This work has made use of data from the Asteroid Terrestrial-impact Last Alert System (ATLAS) project. The Asteroid Terrestrial-impact Last Alert System (ATLAS) project is primarily funded to search for near earth asteroids through NASA grants NN12AR55G, 80NSSC18K0284, and 80NSSC18K1575; byproducts of the NEO search include images and catalogs from the survey area. This work was partially funded by Kepler/K2 grant J1944/80NSSC19K0112 and HST GO-15889, and STFC grants ST/T000198/1 and ST/S006109/1. The ATLAS science products have been made possible through the contributions of the University of Hawaii Institute for Astronomy, the Queen's University Belfast, the Space Telescope Science Institute, the South African Astronomical Observatory, and The Millennium Institute of Astrophysics (MAS), Chile.

This publication makes use of data products from the Wide-field Infrared Survey Explorer, which is a joint project of the University of California, Los Angeles, and the Jet Propulsion Laboratory/California Institute of Technology, funded by the National Aeronautics and Space Administration. This publication also makes use of data products from NEOWISE, which is a project of the Jet Propulsion Laboratory/California Institute of Technology, funded by the Planetary Science Division of the National Aeronautics and Space Administration. This publication makes use of data products from the Two Micron All Sky Survey, which is a joint project of the University of Massachusetts and the Infrared Processing and Analysis Center/California Institute of Technology, funded by the National Aeronautics and Space Administration and the National Science Foundation. This publication makes use of data products from the Spectro-Photometer for the History of the Universe, Epoch of Reionization and Ices Explorer (SPHEREx), which is a joint project of the Jet Propulsion Laboratory and the California Institute of Technology, and is funded by the National Aeronautics and Space Administration.

The Pan-STARRS1 Surveys (PS1) and the PS1 public science archive have been made possible through contributions by the Institute for Astronomy, the University of Hawaii, the Pan-STARRS Project Office, the Max-Planck Society and its participating institutes, the Max Planck Institute for Astronomy, Heidelberg and the Max Planck Institute for Extraterrestrial Physics, Garching, The Johns Hopkins University, Durham University, the University of Edinburgh, the Queen's University Belfast, the Harvard-Smithsonian Center for Astrophysics, the Las Cumbres Observatory Global Telescope Network Incorporated, the National Central University of Taiwan, the Space Telescope Science Institute, the National Aeronautics and Space Administration under Grant No.~NNX08AR22G issued through the Planetary Science Division of the NASA Science Mission Directorate, the National Science Foundation Grant No.~AST-1238877, the University of Maryland, Eotvos Lorand University (ELTE), the Los Alamos National Laboratory, and the Gordon and Betty Moore Foundation. This paper includes data collected with the TESS mission, obtained from the MAST data archive at the Space Telescope Science Institute (STScI). Funding for US Institutions for the TESS mission is provided by the NASA Explorer Program. STScI is operated by the Association of Universities for Research in Astronomy, Inc., under NASA contract NAS5-26555.

The Digitized Sky Survey was produced at the Space Telescope Science Institute under U.S. Government grant NAG W-2166. The images of these surveys are based on photographic data obtained using the Oschin Schmidt Telescope on Palomar Mountain and the UK Schmidt Telescope. The plates were processed into the present compressed digital form with the permission of these institutions. The National Geographic Society--Palomar Observatory Sky Atlas (POSS-I) was made by the California Institute of Technology with grants from the National Geographic Society. The Second Palomar Observatory Sky Survey (POSS-II) was made by the California Institute of Technology with funds from the National Science Foundation, NASA, the National Geographic Society, the Sloan Foundation, the Samuel Oschin Foundation, and the Eastman Kodak Corporation. The Oschin Schmidt Telescope is operated by the California Institute of Technology and Palomar Observatory.

The authors take full responsibility for the contents of this paper and of the code. Large language models (Claude Opus 5.5, Claude Fable 5.2, and Gemini 4 Neon) were used, under author supervision, to write, audit, and run the analysis code, to search the literature, to draft and edit the text, to make the figures, and to measure the numbers that the text quotes. We validated that work in four ways. Every number in the text is traced to a script in the repository, to the data file that the script writes, or to a cited paper. Each measurement was cross-checked against an independent route where one exists: the event in four surveys and three ZTF fields, the extinction from a dust map and from cluster stars, and the dust map read both through the \texttt{dustmaps} package and directly from the map file, which agree to 0.9~per~cent. Every bibliography entry was checked against the NASA Astrophysics Data System, and each claim about another paper against that paper's abstract or text. All references and AI edits were hand-checked by the authors. Successive versions were also reviewed by Valency Review~0.1.0, an automated reviewer on the Valency Hub, and revised in response. The review of the published version is public with the paper \citep{ValencyReview2026}. OJAp's policy on generative AI does not treat such tools as authors, and responsibility for accuracy remains with the listed authors.
\end{acknowledgments}

\section*{Data availability}

The photometry as fetched, the scripts that fetched and analyzed it, and the scripts that draw every figure are available at \url{https://github.com/guillochon/gaia-eclipse-420}.

\facilities{Gaia, PO:1.2m, ATLAS, NEOWISE, WISE, PS1, CTIO:2MASS, FLWO:2MASS, TESS, SPHEREx}

\software{Astropy \citep{Astropy2022}, astroquery \citep{Ginsburg2019}, dustmaps \citep{Green2018}, dynesty \citep{Speagle2020,Koposov2024}, emcee \citep{ForemanMackey2013}, GaiaXPy \citep{RuzMieres2024}, Matplotlib \citep{Hunter2007}, miepython \citep{Prahl2025}, NumPy \citep{Harris2020}, Photutils \citep{Bradley2026}, reproject \citep{Robitaille2020}, SciPy \citep{Virtanen2020}}

\appendix

\section{Likelihood, priors, and posterior of the occulter model}
\label{app:corner}

The joint likelihood is Gaussian in every band,
\begin{equation}
\ln\mathcal{L} = -\frac{1}{2}\sum_i \left[\frac{(y_i - m_i)^2}{\sigma_i^2 + j_b^2} + \ln 2\pi\left(\sigma_i^2 + j_b^2\right)\right],
\end{equation}
where $\sigma_i$ is the catalog error of point $i$ and $j_b$ is the extra scatter of its band $b$. For Gaia $G$, ZTF $r$, and NEOWISE W1, $y_i$ is the flux as a fraction of its level outside MJD~58700--58950 and the model is $m_i = T_b(t_i)$. For ATLAS $o$ and $c$, $y_i$ is the nightly median difference flux and $m_i = F_{0,b}\,[T_b(t_i) - 1] + z_b$, with the out-of-eclipse flux $F_{0,b}$ and the baseline level $z_b$ free. Each ATLAS point is one night: $t_i$ is the median time of its exposures and $\sigma_i$ is the median of their catalog errors divided by the square root of their number. A ZTF $r$ night with more than 20 exposures is combined in the same way. The transmission is
\begin{equation}
T_b(t) = \sum_x W(x)\,\exp\left[-k_b\,\tau\!\left(t - t_0 + x w / 2\right)\right],
\end{equation}
summed over 59 chords at $-1 < x < 1$ across the limb-darkened disk with weights $W(x)$ that sum to one, and $\tau = 0$ ahead of the edge. The argument of $\tau$ is the time since the edge reached the chord at $x$, so $L$ is in days. The optical-depth scales are $k_r = k_c = 1$ and $k_o = k_G$, with $k_G$ and $k_{\rm W1}$ free. The fit uses the 260~d between MJD~58690 and 58950, and the one ZTF night with 140 exposures enters as a single binned point. Three variations leave the limits on $w$ in place. With 959 chords in place of 59, the upper limits are 44.6 and 49.0~hr, within 0.4~hr of those in Section~\ref{sec:model}, and the sharp-edge fit to the ingress window keeps its best fit at $w = 42$~hr. The ZTF points are catalog detections, so near minimum the catalog could have kept the exposures that scattered bright and lost those that scattered faint. Without any ZTF $r$ point from the faint phase (30 of 179 points), the depth at minimum rests on Gaia and the ATLAS forced photometry, the upper limits are 43 and 47~hr, the maximum-likelihood optical depth at the edge falls from 2.33 to 2.09, and crossings shorter than 17~hr lie 0.5 to 0.6 below the maximum in $\ln L$ instead of 1.8. With the error of each nightly median enlarged to that of a single exposure, as if the exposures of a night were fully correlated, the limits are 45.0 and 49.2~hr.

Table~\ref{tab:priors} lists the prior of every parameter. All are flat between the bounds given, which leaves 16 parameters for the one-component profile and 19 for the two-component profile. The nested-sampling evidence is normalized over the allowed region of the prior, and each nested run began with 600 live points and ended with about 10,000 effective samples.

\begin{table}[ht]
\centering
\caption{Priors of the occulter model. Every prior is flat between the bounds. The scale length $L$ is in days of travel behind the edge, and $j$ is the extra scatter of a band. The prior confines $\ln w$ to the intervals whose periods are allowed (Section~\ref{sec:recurrence}), which begin at $w = 13.6$~hr.}
\label{tab:priors}
\small
\setlength{\tabcolsep}{4pt}
\begin{tabular}{@{}ll@{}}
\toprule
Parameter & Bounds \\
\midrule
$t_0$ (MJD) & 58755 to 58765 \\
$\ln(w / 1\,\mathrm{d})$ & $-3$ to 1.5 (1.2 to 108~hr) \\
$\tau_0$, each component & 0 to 8 \\
$L$, first component & 0.5 to 200~d \\
$L$, second component & 0.5 to 300~d, above the first \\
$\beta$, each component & 0.3 to 8 \\
$k_G$ & 0.5 to 1.6 \\
$k_{\rm W1}$ & 0 to 1.5 \\
$F_{0,o}$ & 100 to 600~$\mu$Jy \\
$F_{0,c}$ & 30 to 300~$\mu$Jy \\
$z_o$, $z_c$ & $-60$ to 60~$\mu$Jy \\
$\ln j_G$, $\ln j_r$, $\ln j_{\rm W1}$ & $-8$ to 0 ($j$ as a fraction of flux) \\
$\ln j_o$, $\ln j_c$ & $-1$ to 5 ($j$ in $\mu$Jy) \\
\bottomrule
\end{tabular}
\end{table}

\begin{figure*}[t]
\centering
\includegraphics[width=\textwidth]{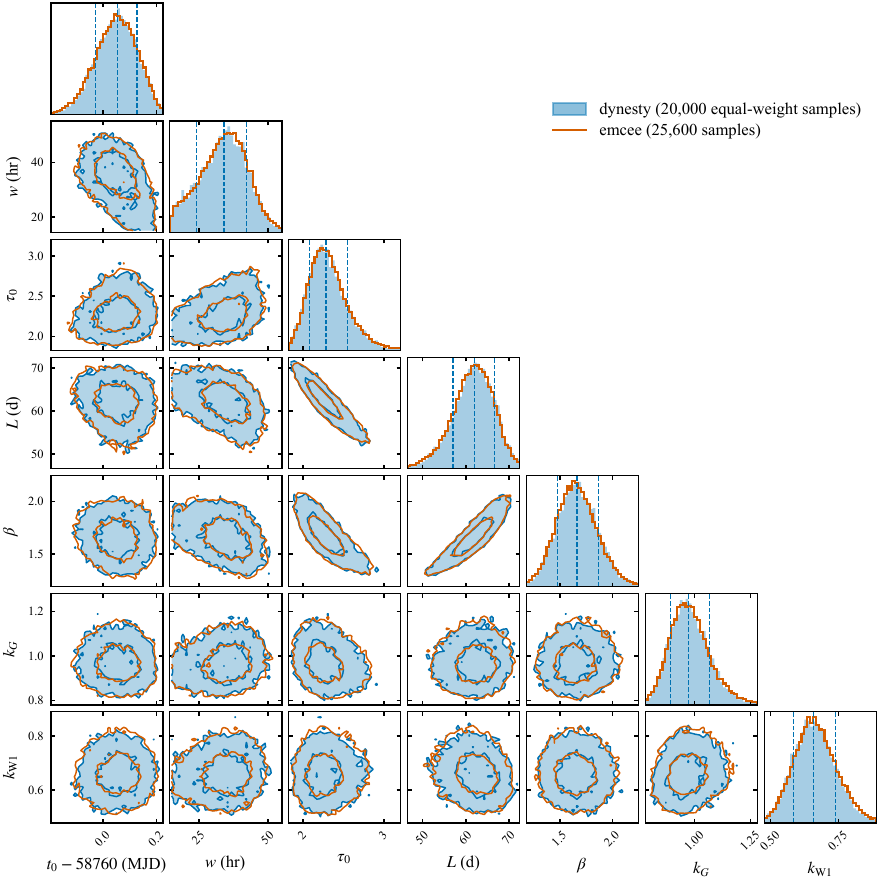}
\caption{Posterior of the one-component occulter model from \texttt{dynesty} (blue, filled) and \texttt{emcee} (orange). Panels show the edge time $t_0$, crossing time $w$, edge optical depth $\tau_0$ in $r$, scale length $L$, exponent $\beta$, and the optical-depth scales $k_G$ and $k_{\rm W1}$ relative to ZTF $r$. The nine survey flux, baseline, and scatter parameters are omitted. Contours enclose 39 and 86~per~cent of the samples, and dashed lines mark the \texttt{dynesty} 16th, 50th, and 84th percentiles. The two samplers agree.}
\label{fig:corner}
\end{figure*}

Figure~\ref{fig:corner} compares the one-component posteriors from \texttt{emcee} and \texttt{dynesty} for the seven parameters that set the shape and colors of the occulter. The two samplers agree on every parameter. The posterior of the crossing time $w$ ends at 13.6~hr, the edge of the prior on $w$ (Section~\ref{sec:recurrence}), and above that it has a tail toward short crossings, where the likelihood is nearly flat. The edge optical depth $\tau_0$, the scale length $L$, and the exponent $\beta$ are strongly correlated, because a deeper edge with a shorter, steeper decay produces nearly the same light curve.

\section{Archival photographic plates}
\label{app:poss}

\begin{figure*}[t]
\centering
\includegraphics[width=\textwidth]{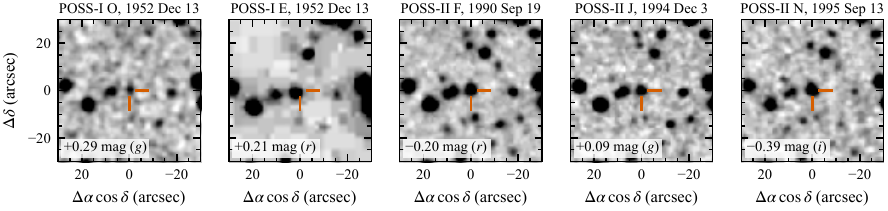}
\caption{The star on the five POSS-I and POSS-II plates that cover it. Each panel is a Digitized Sky Survey scan resampled to $60'' \times 60''$ around the Gaia DR4 position (north up, east left), and the orange ticks mark the star. Titles give the plate series and date, and the labels give the star's brightness relative to its Pan-STARRS1 mean in the band named, where a negative value is fainter. The star is at its normal brightness on every plate. The source $7.1''$ to its east is a Gaia neighbor 1.4~mag fainter in $G$.}
\label{fig:poss}
\end{figure*}

Digitized Sky Survey scans of five plates from POSS-I \citep{Minkowski1963} and POSS-II \citep{Reid1991} cover the star: POSS-I O and E from 1952 December~13, POSS-II F from 1990 September~19, J from 1994 December~3, and N from 1995 September~13 (Figure~\ref{fig:poss}). The star is detected on all five. We measured its flux in a $3''$ aperture, with the background from an annulus at $9''$--$15''$, and did the same for 135--156 isolated Pan-STARRS1 point sources in an $8'$ cutout of each plate. We calibrated each plate to the nearest Pan-STARRS1 band ($g$ for O and J, $r$ for E and F, $i$ for N) with a cubic in the instrumental magnitude and a linear color term. Relative to its Pan-STARRS1 mean, the star is $+0.29 \pm 0.19$, $+0.21 \pm 0.28$, $-0.20 \pm 0.06$, $+0.09 \pm 0.08$, and $-0.39 \pm 0.10$~mag brighter on the O, E, F, J, and N plates, where each error is the scatter of the comparison stars within 0.6~mag of the star. The largest offset, on the N plate, rests on an extrapolated color term, because the star is redder in $i - z$ than 97~per~cent of the Pan-STARRS1 stars in the field.

At its 2019 minimum the star was 3~mag fainter than normal, so none of the plates caught it near such a minimum. They do not exclude a shallower phase: the F plate has the star at 83~per~cent of its normal flux, and the N plate at 70~per~cent on an extrapolated color term. Applying the criterion of Section~\ref{sec:recurrence} to each plate, for every period that the section allows up to 218~yr, the plates other than N exclude 14 narrow ranges of period between 7.4 and 67~yr, which together make up 3.6~per~cent of the allowed range in $\log P$.

The plates also give the position of the star four decades before Gaia. We measured Gaussian centroids of the star and of 116--128 isolated Gaia DR4 stars on each plate, moved the Gaia positions from the DR4 reference epoch (2017.5) to the plate date with their proper motions, and fit a cubic plate model. On every plate the star lies $0.03''$--$0.16''$ east and $0.01''$--$0.17''$ north of its predicted position. An offset that is the same on every plate does not measure motion: the neighbor $7.1''$ due east ($G = 19.2$) pulls the centroid east, and the star is redder in $G_{\rm BP} - G_{\rm RP}$ than 99~per~cent of the reference stars. A fit with a free constant offset gives a mean proper motion over 1952--1995 that differs from DR4 by $+0.3 \pm 2.0$~mas~yr$^{-1}$ in right ascension and $+2.0 \pm 2.3$~mas~yr$^{-1}$ in declination ($1\sigma$, from the scatter of the comparison stars within 1~mag of the star). The plates therefore agree with DR4, but their precision is about 80 times too coarse to detect the 0.026~mas~yr$^{-1}$ change expected from a $0.3\,M_\odot$ companion at 19~au (Section~\ref{sec:tests}).

\bibliographystyle{aasjournalv7}
\bibliography{references}

\begin{thebibliography}{}
\expandafter\ifx\csname natexlab\endcsname\relax\def\natexlab#1{#1}\fi
\providecommand{\url}[1]{\href{#1}{#1}}
\providecommand{\dodoi}[1]{doi:~\href{http://doi.org/#1}{\nolinkurl{#1}}}
\providecommand{\doeprint}[1]{\href{http://ascl.net/#1}{\nolinkurl{http://ascl.net/#1}}}
\providecommand{\doarXiv}[1]{\href{https://arxiv.org/abs/#1}{\nolinkurl{https://arxiv.org/abs/#1}}}

\bibitem[{F. {Allard} {et~al.}(2012){Allard}, {Homeier}, {Freytag}, \& {Sharp}}]{Allard2012}
{Allard}, F., {Homeier}, D., {Freytag}, B., \& {Sharp}, C.~M. 2012, \bibinfo{title}{{Atmospheres From Very Low-Mass Stars to Extrasolar Planets},} in EAS Publications Series, Vol.~57, EAS Publications Series, ed. C.~{Reyl{\'e}}, C.~{Charbonnel}, \& M.~{Schultheis} (EDP), 3--43, \dodoi{10.1051/eas/1257001}

\bibitem[{M. {Ansdell} {et~al.}(2016){Ansdell}, {Gaidos}, {Rappaport}, {Jacobs}, {LaCourse}, {et~al.}}]{Ansdell2016}
{Ansdell}, M., {Gaidos}, E., {Rappaport}, S.~A., {et~al.} 2016, \bibinfo{title}{{Young ``Dipper'' Stars in Upper Sco and Oph Observed by K2},} \apj, 816, 69, \dodoi{10.3847/0004-637X/816/2/69}

\bibitem[{{Astropy Collaboration} {et~al.}(2022){Astropy Collaboration}, {Price-Whelan}, {Lim}, {Earl}, {Starkman}, {et~al.}}]{Astropy2022}
{Astropy Collaboration}, {Price-Whelan}, A.~M., {Lim}, P.~L., {et~al.} 2022, \bibinfo{title}{{The Astropy Project: Sustaining and Growing a Community-oriented Open-source Project and the Latest Major Release (v5.0) of the Core Package},} \apj, 935, 167, \dodoi{10.3847/1538-4357/ac7c74}

\bibitem[{C.~A.~L. {Bailer-Jones} {et~al.}(2021){Bailer-Jones}, {Rybizki}, {Fouesneau}, {Demleitner}, \& {Andrae}}]{BailerJones2021}
{Bailer-Jones}, C.~A.~L., {Rybizki}, J., {Fouesneau}, M., {Demleitner}, M., \& {Andrae}, R. 2021, \bibinfo{title}{{Estimating Distances from Parallaxes. V. Geometric and Photogeometric Distances to 1.47 Billion Stars in Gaia Early Data Release 3},} \aj, 161, 147, \dodoi{10.3847/1538-3881/abd806}

\bibitem[{I. {Baraffe} {et~al.}(2015){Baraffe}, {Homeier}, {Allard}, \& {Chabrier}}]{Baraffe2015}
{Baraffe}, I., {Homeier}, D., {Allard}, F., \& {Chabrier}, G. 2015, \bibinfo{title}{{New evolutionary models for pre-main sequence and main sequence low-mass stars down to the hydrogen-burning limit},} \aap, 577, A42, \dodoi{10.1051/0004-6361/201425481}

\bibitem[{E.~C. {Bellm} {et~al.}(2019){Bellm}, {Kulkarni}, {Graham}, {Dekany}, {Smith}, {et~al.}}]{Bellm2019}
{Bellm}, E.~C., {Kulkarni}, S.~R., {Graham}, M.~J., {et~al.} 2019, \bibinfo{title}{{The Zwicky Transient Facility: System Overview, Performance, and First Results},} \pasp, 131, 018002, \dodoi{10.1088/1538-3873/aaecbe}

\bibitem[{T.~S. {Boyajian} {et~al.}(2016){Boyajian}, {LaCourse}, {Rappaport}, {Fabrycky}, {Fischer}, {et~al.}}]{Boyajian2016}
{Boyajian}, T.~S., {LaCourse}, D.~M., {Rappaport}, S.~A., {et~al.} 2016, \bibinfo{title}{{Planet Hunters IX. KIC 8462852 - where's the flux?},} \mnras, 457, 3988, \dodoi{10.1093/mnras/stw218}

\bibitem[{L. {Bradley} {et~al.}(2026){Bradley}, {Sip{\H{o}}cz}, {Robitaille}, {Tollerud}, {Vin{\'\i}cius}, {et~al.}}]{Bradley2026}
{Bradley}, L., {Sip{\H{o}}cz}, B.~M., {Robitaille}, T.~P., {et~al.} 2026, {Photutils}, Zenodo, \dodoi{10.5281/zenodo.19636730}

\bibitem[{J.~A. {Cardelli} {et~al.}(1989){Cardelli}, {Clayton}, \& {Mathis}}]{Cardelli1989}
{Cardelli}, J.~A., {Clayton}, G.~C., \& {Mathis}, J.~S. 1989, \bibinfo{title}{{The Relationship between Infrared, Optical, and Ultraviolet Extinction},} \apj, 345, 245, \dodoi{10.1086/167900}

\bibitem[{S.~M. {Carroll} {et~al.}(1991){Carroll}, {Guinan}, {McCook}, \& {Donahue}}]{Carroll1991}
{Carroll}, S.~M., {Guinan}, E.~F., {McCook}, G.~P., \& {Donahue}, R.~A. 1991, \bibinfo{title}{{Interpreting Epsilon Aurigae},} \apj, 367, 278, \dodoi{10.1086/169626}

\bibitem[{K.~C. {Chambers} {et~al.}(2016){Chambers}, {Magnier}, {Metcalfe}, {Flewelling}, {Huber}, {et~al.}}]{Chambers2016}
{Chambers}, K.~C., {Magnier}, E.~A., {Metcalfe}, N., {et~al.} 2016, \bibinfo{title}{{The Pan-STARRS1 Surveys},} arXiv e-prints, arXiv:1612.05560, \dodoi{10.48550/arXiv.1612.05560}

\bibitem[{E.~I. {Chiang} \& R.~A. {Murray-Clay}(2004){Chiang} \& {Murray-Clay}}]{Chiang2004}
{Chiang}, E.~I., \& {Murray-Clay}, R.~A. 2004, \bibinfo{title}{{The Circumbinary Ring of KH 15D},} \apj, 607, 913, \dodoi{10.1086/383522}

\bibitem[{Y.-K. {Chiang}(2023){Chiang}}]{Chiang2023}
{Chiang}, Y.-K. 2023, \bibinfo{title}{{Corrected SFD: A More Accurate Galactic Dust Map with Minimal Extragalactic Contamination},} \apj, 958, 118, \dodoi{10.3847/1538-4357/acf4a1}

\bibitem[{A.~M. {Cody} {et~al.}(2014){Cody}, {Stauffer}, {Baglin}, {Micela}, {Rebull}, {et~al.}}]{Cody2014}
{Cody}, A.~M., {Stauffer}, J., {Baglin}, A., {et~al.} 2014, \bibinfo{title}{{CSI 2264: Simultaneous Optical and Infrared Light Curves of Young Disk-bearing Stars in NGC 2264 with CoRoT and Spitzer{\textemdash}Evidence for Multiple Origins of Variability},} \aj, 147, 82, \dodoi{10.1088/0004-6256/147/4/82}

\bibitem[{B.~P. {Crill} {et~al.}(2020){Crill}, {Werner}, {Akeson}, {Ashby}, {Bleem}, {et~al.}}]{Crill2020}
{Crill}, B.~P., {Werner}, M., {Akeson}, R., {et~al.} 2020, \bibinfo{title}{{SPHEREx: NASA's near-infrared spectrophotometric all-sky survey},} in Society of Photo-Optical Instrumentation Engineers (SPIE) Conference Series, Vol. 11443, Space Telescopes and Instrumentation 2020: Optical, Infrared, and Millimeter Wave, ed. M.~{Lystrup} \& M.~D. {Perrin}, 114430I, \dodoi{10.1117/12.2567224}

\bibitem[{F. {De Angeli} {et~al.}(2023){De Angeli}, {Weiler}, {Montegriffo}, {Evans}, {Riello}, {et~al.}}]{DeAngeli2023}
{De Angeli}, F., {Weiler}, M., {Montegriffo}, P., {et~al.} 2023, \bibinfo{title}{{Gaia Data Release 3. Processing and validation of BP/RP low-resolution spectral data},} \aap, 674, A2, \dodoi{10.1051/0004-6361/202243680}

\bibitem[{G. {Edenhofer} {et~al.}(2024){Edenhofer}, {Zucker}, {Frank}, {Saydjari}, {Speagle}, {et~al.}}]{Edenhofer2024}
{Edenhofer}, G., {Zucker}, C., {Frank}, P., {et~al.} 2024, \bibinfo{title}{{A parsec-scale Galactic 3D dust map out to 1.25 kpc from the Sun},} \aap, 685, A82, \dodoi{10.1051/0004-6361/202347628}

\bibitem[{D. {Foreman-Mackey} {et~al.}(2013){Foreman-Mackey}, {Hogg}, {Lang}, \& {Goodman}}]{ForemanMackey2013}
{Foreman-Mackey}, D., {Hogg}, D.~W., {Lang}, D., \& {Goodman}, J. 2013, \bibinfo{title}{{emcee: The MCMC Hammer},} \pasp, 125, 306, \dodoi{10.1086/670067}

\bibitem[{R. {For{\'e}s-Toribio} {et~al.}(2025){For{\'e}s-Toribio}, {JoHantgen}, {Kochanek}, {Jorstad}, {Hermes}, {et~al.}}]{ForesToribio2025}
{For{\'e}s-Toribio}, R., {JoHantgen}, B., {Kochanek}, C.~S., {et~al.} 2025, \bibinfo{title}{{ASASSN-24fw: An 8-month long, 4.1 mag, optically achromatic and polarized dimming event},} The Open Journal of Astrophysics, 8, 114, \dodoi{10.33232/001c.143105}

\bibitem[{{Gaia Collaboration} {et~al.}(2026){Gaia Collaboration}, {Brown}, {Vallenari}, {Sahlmann}, {de Bruijne}, {et~al.}}]{GaiaCollaboration2026}
{Gaia Collaboration}, {Brown}, A.~G.~A., {Vallenari}, A., {et~al.} 2026, \bibinfo{title}{{Gaia Data Release 4. Content and Properties},} arXiv e-prints, arXiv:2612.06191, \dodoi{10.48550/arXiv.2612.06191}

\bibitem[{{Gaia Collaboration} {et~al.}(2023){Gaia Collaboration}, {Montegriffo}, {Bellazzini}, {De Angeli}, {Andrae}, {et~al.}}]{GaiaCollaboration2023}
{Gaia Collaboration}, {Montegriffo}, P., {Bellazzini}, M., {et~al.} 2023, \bibinfo{title}{{Gaia Data Release 3. The Galaxy in your preferred colours: Synthetic photometry from Gaia low-resolution spectra},} \aap, 674, A33, \dodoi{10.1051/0004-6361/202243709}

\bibitem[{{Gaia Collaboration} {et~al.}(2016){Gaia Collaboration}, {Prusti}, {de Bruijne}, {Brown}, {Vallenari}, {et~al.}}]{GaiaCollaboration2016}
{Gaia Collaboration}, {Prusti}, T., {de Bruijne}, J.~H.~J., {et~al.} 2016, \bibinfo{title}{{The Gaia mission},} \aap, 595, A1, \dodoi{10.1051/0004-6361/201629272}

\bibitem[{A. {Ginsburg} {et~al.}(2019){Ginsburg}, {Sip{\H{o}}cz}, {Brasseur}, {Cowperthwaite}, {Craig}, {et~al.}}]{Ginsburg2019}
{Ginsburg}, A., {Sip{\H{o}}cz}, B.~M., {Brasseur}, C.~E., {et~al.} 2019, \bibinfo{title}{{astroquery: An Astronomical Web-querying Package in Python},} \aj, 157, 98, \dodoi{10.3847/1538-3881/aafc33}

\bibitem[{G.~M. {Green}(2018){Green}}]{Green2018}
{Green}, G.~M. 2018, \bibinfo{title}{{dustmaps: A Python interface for maps of interstellar dust},} The Journal of Open Source Software, 3, 695, \dodoi{10.21105/joss.00695}

\bibitem[{C.~R. {Harris} {et~al.}(2020){Harris}, {Millman}, {van der Walt}, {Gommers}, {Virtanen}, {et~al.}}]{Harris2020}
{Harris}, C.~R., {Millman}, K.~J., {van der Walt}, S.~J., {et~al.} 2020, \bibinfo{title}{{Array programming with NumPy},} \nat, 585, 357, \dodoi{10.1038/s41586-020-2649-2}

\bibitem[{Z. {He} {et~al.}(2022){He}, {Wang}, {Luo}, {Li}, {Liu}, \& {Jiang}}]{He2022}
{He}, Z., {Wang}, K., {Luo}, Y., {et~al.} 2022, \bibinfo{title}{{A Blind All-sky Search for Star Clusters in Gaia EDR3: 886 Clusters within 1.2 kpc of the Sun},} \apjs, 262, 7, \dodoi{10.3847/1538-4365/ac7c17}

\bibitem[{D.~W. {Hoard} {et~al.}(2010){Hoard}, {Howell}, \& {Stencel}}]{Hoard2010}
{Hoard}, D.~W., {Howell}, S.~B., \& {Stencel}, R.~E. 2010, \bibinfo{title}{{Taming the Invisible Monster: System Parameter Constraints for epsilon Aurigae from the Far-ultraviolet to the Mid-infrared},} \apj, 714, 549, \dodoi{10.1088/0004-637X/714/1/549}

\bibitem[{K.~W. {Hodapp} {et~al.}(2024){Hodapp}, {Gaidos}, {Kenworthy}, {Tucker}, {Shappee}, {et~al.}}]{Hodapp2024}
{Hodapp}, K.~W., {Gaidos}, E., {Kenworthy}, M.~A., {et~al.} 2024, \bibinfo{title}{{An Episode of Occultation Events in Gaia21bcv},} \aj, 167, 85, \dodoi{10.3847/1538-3881/ad1931}

\bibitem[{J.~D. {Hunter}(2007){Hunter}}]{Hunter2007}
{Hunter}, J.~D. 2007, \bibinfo{title}{{Matplotlib: A 2D Graphics Environment},} Computing in Science and Engineering, 9, 90, \dodoi{10.1109/MCSE.2007.55}

\bibitem[{B. {JoHantgen} {et~al.}(2026){JoHantgen}, {Rowan}, {For{\'e}s-Toribio}, {Kochanek}, {Stanek}, {et~al.}}]{JoHantgen2026}
{JoHantgen}, B., {Rowan}, D.~M., {For{\'e}s-Toribio}, R., {et~al.} 2026, \bibinfo{title}{{A Systematic Search for Big Dippers in ASAS-SN},} The Open Journal of Astrophysics, 9, 56224, \dodoi{10.33232/001c.156224}

\bibitem[{K.~E. {Kearns} \& W. {Herbst}(1998){Kearns} \& {Herbst}}]{Kearns1998}
{Kearns}, K.~E., \& {Herbst}, W. 1998, \bibinfo{title}{{Additional Periodic Variables in NGC 2264},} \aj, 116, 261, \dodoi{10.1086/300426}

\bibitem[{G.~M. {Kennedy} \& M.~C. {Wyatt}(2011){Kennedy} \& {Wyatt}}]{Kennedy2011}
{Kennedy}, G.~M., \& {Wyatt}, M.~C. 2011, \bibinfo{title}{{Collisional evolution of irregular satellite swarms: detectable dust around Solar system and extrasolar planets},} \mnras, 412, 2137, \dodoi{10.1111/j.1365-2966.2010.18041.x}

\bibitem[{M.~A. {Kenworthy} {et~al.}(2015){Kenworthy}, {Lacour}, {Kraus}, {Triaud}, {Mamajek}, {et~al.}}]{Kenworthy2015b}
{Kenworthy}, M.~A., {Lacour}, S., {Kraus}, A., {et~al.} 2015, \bibinfo{title}{{Mass and period limits on the ringed companion transiting the young star J1407},} \mnras, 446, 411, \dodoi{10.1093/mnras/stu2067}

\bibitem[{M.~A. {Kenworthy} \& E.~E. {Mamajek}(2015){Kenworthy} \& {Mamajek}}]{Kenworthy2015a}
{Kenworthy}, M.~A., \& {Mamajek}, E.~E. 2015, \bibinfo{title}{{Modeling Giant Extrasolar Ring Systems in Eclipse and the Case of J1407b: Sculpting by Exomoons?},} \apj, 800, 126, \dodoi{10.1088/0004-637X/800/2/126}

\bibitem[{S. {Koposov} {et~al.}(2024){Koposov}, {Speagle}, {Barbary}, {Ashton}, {Bennett}, {et~al.}}]{Koposov2024}
{Koposov}, S., {Speagle}, J., {Barbary}, K., {et~al.} 2024, {dynesty}, v2.1.4 Zenodo, \dodoi{10.5281/zenodo.3348367}

\bibitem[{A. {Mainzer} {et~al.}(2014){Mainzer}, {Bauer}, {Cutri}, {Grav}, {Masiero}, {et~al.}}]{Mainzer2014}
{Mainzer}, A., {Bauer}, J., {Cutri}, R.~M., {et~al.} 2014, \bibinfo{title}{{Initial Performance of the NEOWISE Reactivation Mission},} \apj, 792, 30, \dodoi{10.1088/0004-637X/792/1/30}

\bibitem[{K. {Malanchev} {et~al.}(2023){Malanchev}, {Kornilov}, {Pruzhinskaya}, {Ishida}, {Aleo}, {et~al.}}]{Malanchev2023}
{Malanchev}, K., {Kornilov}, M.~V., {Pruzhinskaya}, M.~V., {et~al.} 2023, \bibinfo{title}{{The SNAD Viewer: Everything You Want to Know about Your Favorite ZTF Object},} \pasp, 135, 024503, \dodoi{10.1088/1538-3873/acb292}

\bibitem[{E.~E. {Mamajek} {et~al.}(2012){Mamajek}, {Quillen}, {Pecaut}, {Moolekamp}, {Scott}, {et~al.}}]{Mamajek2012}
{Mamajek}, E.~E., {Quillen}, A.~C., {Pecaut}, M.~J., {et~al.} 2012, \bibinfo{title}{{Planetary Construction Zones in Occultation: Discovery of an Extrasolar Ring System Transiting a Young Sun-like Star and Future Prospects for Detecting Eclipses by Circumsecondary and Circumplanetary Disks},} \aj, 143, 72, \dodoi{10.1088/0004-6256/143/3/72}

\bibitem[{R.~G. {Martin} \& S.~H. {Lubow}(2011){Martin} \& {Lubow}}]{Martin2011}
{Martin}, R.~G., \& {Lubow}, S.~H. 2011, \bibinfo{title}{{Tidal truncation of circumplanetary discs},} \mnras, 413, 1447, \dodoi{10.1111/j.1365-2966.2011.18228.x}

\bibitem[{F.~J. {Masci} {et~al.}(2019){Masci}, {Laher}, {Rusholme}, {Shupe}, {Groom}, {et~al.}}]{Masci2019}
{Masci}, F.~J., {Laher}, R.~R., {Rusholme}, B., {et~al.} 2019, \bibinfo{title}{{The Zwicky Transient Facility: Data Processing, Products, and Archive},} \pasp, 131, 018003, \dodoi{10.1088/1538-3873/aae8ac}

\bibitem[{M. {Mikolajewski} \& D. {Graczyk}(1999){Mikolajewski} \& {Graczyk}}]{Mikolajewski1999}
{Mikolajewski}, M., \& {Graczyk}, D. 1999, \bibinfo{title}{{Is the eclipsing variable EE CEP a cousin of epsilon Aur?},} \mnras, 303, 521, \dodoi{10.1046/j.1365-8711.1999.02257.x}

\bibitem[{R.~L. {Minkowski} \& G.~O. {Abell}(1963){Minkowski} \& {Abell}}]{Minkowski1963}
{Minkowski}, R.~L., \& {Abell}, G.~O. 1963, \bibinfo{title}{{The National Geographic Society-Palomar Observatory Sky Survey},} in Basic Astronomical Data: Stars and Stellar Systems, ed. K.~A. {Strand} (Chicago: University of Chicago Press), 481

\bibitem[{P. {Montegriffo} {et~al.}(2023){Montegriffo}, {De Angeli}, {Andrae}, {Riello}, {Pancino}, {et~al.}}]{Montegriffo2023}
{Montegriffo}, P., {De Angeli}, F., {Andrae}, R., {et~al.} 2023, \bibinfo{title}{{Gaia Data Release 3. External calibration of BP/RP low-resolution spectroscopic data},} \aap, 674, A3, \dodoi{10.1051/0004-6361/202243880}

\bibitem[{A.~J. {Mustill} {et~al.}(2024){Mustill}, {Davies}, \& {Kenworthy}}]{Mustill2024}
{Mustill}, A.~J., {Davies}, M.~B., \& {Kenworthy}, M.~A. 2024, \bibinfo{title}{{The formation of transiting circumplanetary debris discs from the disruption of satellite systems during planet-planet scattering},} \mnras, 530, 3606, \dodoi{10.1093/mnras/stae1074}

\bibitem[{M.~J. {Pecaut} \& E.~E. {Mamajek}(2013){Pecaut} \& {Mamajek}}]{Pecaut2013}
{Pecaut}, M.~J., \& {Mamajek}, E.~E. 2013, \bibinfo{title}{{Intrinsic Colors, Temperatures, and Bolometric Corrections of Pre-main-sequence Stars},} \apjs, 208, 9, \dodoi{10.1088/0067-0049/208/1/9}

\bibitem[{S. {Prahl}(2025){Prahl}}]{Prahl2025}
{Prahl}, S. 2025, {miepython: Pure python calculation of Mie scattering}, v3.0.2 Zenodo, \dodoi{10.5281/zenodo.7949263}

\bibitem[{T.~H. {Pramono} {et~al.}(2024){Pramono}, {Kenworthy}, \& {van Boekel}}]{Pramono2024}
{Pramono}, T.~H., {Kenworthy}, M.~A., \& {van Boekel}, R. 2024, \bibinfo{title}{{ASASSN-21js: A multi-year transit of a ringed disc},} \aap, 688, L11, \dodoi{10.1051/0004-6361/202450288}

\bibitem[{S. {Rappaport} {et~al.}(2018){Rappaport}, {Vanderburg}, {Jacobs}, {LaCourse}, {Jenkins}, {et~al.}}]{Rappaport2018}
{Rappaport}, S., {Vanderburg}, A., {Jacobs}, T., {et~al.} 2018, \bibinfo{title}{{Likely transiting exocomets detected by Kepler},} \mnras, 474, 1453, \dodoi{10.1093/mnras/stx2735}

\bibitem[{S. {Rappaport} {et~al.}(2019){Rappaport}, {Zhou}, {Vanderburg}, {Mann}, {Kristiansen}, {et~al.}}]{Rappaport2019}
{Rappaport}, S., {Zhou}, G., {Vanderburg}, A., {et~al.} 2019, \bibinfo{title}{{Deep long asymmetric occultation in EPIC 204376071},} \mnras, 485, 2681, \dodoi{10.1093/mnras/stz537}

\bibitem[{I.~N. {Reid} {et~al.}(1991){Reid}, {Brewer}, {Brucato}, {McKinley}, {Maury}, {et~al.}}]{Reid1991}
{Reid}, I.~N., {Brewer}, C., {Brucato}, R.~J., {et~al.} 1991, \bibinfo{title}{{The Second Palomar Sky Survey},} \pasp, 103, 661, \dodoi{10.1086/132866}

\bibitem[{G.~R. {Ricker} {et~al.}(2015){Ricker}, {Winn}, {Vanderspek}, {Latham}, {Bakos}, {et~al.}}]{Ricker2015}
{Ricker}, G.~R., {Winn}, J.~N., {Vanderspek}, R., {et~al.} 2015, \bibinfo{title}{{Transiting Exoplanet Survey Satellite (TESS)},} Journal of Astronomical Telescopes, Instruments, and Systems, 1, 014003, \dodoi{10.1117/1.JATIS.1.1.014003}

\bibitem[{T. {Robitaille} {et~al.}(2020){Robitaille}, {Deil}, \& {Ginsburg}}]{Robitaille2020}
{Robitaille}, T., {Deil}, C., \& {Ginsburg}, A. 2020, {reproject: Python-based astronomical image reprojection}, Astrophysics Source Code Library, record ascl:2011.023.
\newblock \doeprint{2011.023}

\bibitem[{J.~E. {Rodriguez} {et~al.}(2016){Rodriguez}, {Stassun}, {Lund}, {Siverd}, {Pepper}, {et~al.}}]{Rodriguez2016}
{Rodriguez}, J.~E., {Stassun}, K.~G., {Lund}, M.~B., {et~al.} 2016, \bibinfo{title}{{An Extreme Analogue of {\ensuremath{\epsilon}} Aurigae: An M-giant Eclipsed Every 69 Years by a Large Opaque Disk Surrounding a Small Hot Source},} \aj, 151, 123, \dodoi{10.3847/0004-6256/151/5/123}

\bibitem[{D. {Ruz-Mieres} {et~al.}(2024){Ruz-Mieres} {et~al.}}]{RuzMieres2024}
{Ruz-Mieres}, D., {et~al.} 2024, {GaiaXPy}, v2.1.2 Zenodo, \dodoi{10.5281/zenodo.6558515}

\bibitem[{D.~J. {Schlegel} {et~al.}(1998){Schlegel}, {Finkbeiner}, \& {Davis}}]{Schlegel1998}
{Schlegel}, D.~J., {Finkbeiner}, D.~P., \& {Davis}, M. 1998, \bibinfo{title}{{Maps of Dust Infrared Emission for Use in Estimation of Reddening and Cosmic Microwave Background Radiation Foregrounds},} \apj, 500, 525, \dodoi{10.1086/305772}

\bibitem[{S. {Shah} {et~al.}(2026){Shah}, {Marshall}, {del Burgo}, {Hajdu}, {Rebollido}, {et~al.}}]{Shah2026}
{Shah}, S., {Marshall}, J.~P., {del Burgo}, C., {et~al.} 2026, \bibinfo{title}{{The nature of ASASSN-24fw's occultation: modelling the event as dimming by optically thick rings around a substellar companion},} \mnras, 546, staf2251, \dodoi{10.1093/mnras/staf2251}

\bibitem[{L. {Shingles} {et~al.}(2021){Shingles}, {Smith}, {Young}, {Smartt}, {Tonry}, {et~al.}}]{Shingles2021}
{Shingles}, L., {Smith}, K.~W., {Young}, D.~R., {et~al.} 2021, \bibinfo{title}{{Release of the ATLAS Forced Photometry server for public use},} Transient Name Server AstroNote, 7, 1

\bibitem[{M.~F. {Skrutskie} {et~al.}(2006){Skrutskie}, {Cutri}, {Stiening}, {Weinberg}, {Schneider}, {et~al.}}]{Skrutskie2006}
{Skrutskie}, M.~F., {Cutri}, R.~M., {Stiening}, R., {et~al.} 2006, \bibinfo{title}{{The Two Micron All Sky Survey (2MASS)},} \aj, 131, 1163, \dodoi{10.1086/498708}

\bibitem[{L.~C. {Smith} {et~al.}(2021){Smith}, {Koposov}, {Lucas}, {Sanders}, {Minniti}, {et~al.}}]{Smith2021}
{Smith}, L.~C., {Koposov}, S.~E., {Lucas}, P.~W., {et~al.} 2021, \bibinfo{title}{{VVV-WIT-08: the giant star that blinked},} \mnras, 505, 1992, \dodoi{10.1093/mnras/stab1211}

\bibitem[{J.~S. {Speagle}(2020){Speagle}}]{Speagle2020}
{Speagle}, J.~S. 2020, \bibinfo{title}{{DYNESTY: a dynamic nested sampling package for estimating Bayesian posteriors and evidences},} \mnras, 493, 3132, \dodoi{10.1093/mnras/staa278}

\bibitem[{L.~F.~A. {Teodoro} {et~al.}(2023){Teodoro}, {Kegerreis}, {Estrada}, {{\'C}uk}, {Eke}, {et~al.}}]{Teodoro2023}
{Teodoro}, L.~F.~A., {Kegerreis}, J.~A., {Estrada}, P.~R., {et~al.} 2023, \bibinfo{title}{{A Recent Impact Origin of Saturn's Rings and Mid-sized Moons},} \apj, 955, 137, \dodoi{10.3847/1538-4357/acf4ed}

\bibitem[{J.~L. {Tonry} {et~al.}(2018){Tonry}, {Denneau}, {Heinze}, {Stalder}, {Smith}, {et~al.}}]{Tonry2018}
{Tonry}, J.~L., {Denneau}, L., {Heinze}, A.~N., {et~al.} 2018, \bibinfo{title}{{ATLAS: A High-cadence All-sky Survey System},} \pasp, 130, 064505, \dodoi{10.1088/1538-3873/aabadf}

\bibitem[{A. {Tzanidakis} {et~al.}(2023){Tzanidakis}, {Davenport}, {Bellm}, \& {Wang}}]{Tzanidakis2023}
{Tzanidakis}, A., {Davenport}, J. R.~A., {Bellm}, E.~C., \& {Wang}, Y. 2023, \bibinfo{title}{{Gaia17bpp: A Giant Star with the Deepest and Longest Known Dimming Event},} \apj, 955, 69, \dodoi{10.3847/1538-4357/aceda7}

\bibitem[{A. {Tzanidakis} {et~al.}(2025){Tzanidakis}, {Davenport}, {Caplar}, {Bellm}, {Beebe}, {et~al.}}]{Tzanidakis2025}
{Tzanidakis}, A., {Davenport}, J. R.~A., {Caplar}, N., {et~al.} 2025, \bibinfo{title}{{A Systematic Search for Main-sequence Dipper Stars Using the Zwicky Transient Facility},} \apj, 991, 118, \dodoi{10.3847/1538-4357/adf5bb}

\bibitem[{{Valency Review}(2026)}]{ValencyReview2026}
{Valency Review}. 2026, {Automated review of ``A Deep, Four-Month Eclipse of an M Dwarf by a Candidate Dusty Disk''}, Valency Hub.
\newblock \url{https://hub.valency.io/works/W_m8paqezw}

\bibitem[{D.~M. {van Dam} {et~al.}(2020){van Dam}, {Kenworthy}, {David}, {Mamajek}, {Hillenbrand}, {et~al.}}]{vanDam2020}
{van Dam}, D.~M., {Kenworthy}, M.~A., {David}, T.~J., {et~al.} 2020, \bibinfo{title}{{An Asymmetric Eclipse Seen toward the Pre-main-sequence Binary System V928 Tau},} \aj, 160, 285, \dodoi{10.3847/1538-3881/abc259}

\bibitem[{L. {van der Kamp} {et~al.}(2022){van der Kamp}, {van Dam}, {Kenworthy}, {Mamajek}, \& {Pojma{\'n}ski}}]{vanderKamp2022}
{van der Kamp}, L., {van Dam}, D.~M., {Kenworthy}, M.~A., {Mamajek}, E.~E., \& {Pojma{\'n}ski}, G. 2022, \bibinfo{title}{{K2 discovery of a circumsecondary disk transiting EPIC 220208795},} \aap, 658, A38, \dodoi{10.1051/0004-6361/202142063}

\bibitem[{P. {Virtanen} {et~al.}(2020){Virtanen}, {Gommers}, {Oliphant}, {Haberland}, {Reddy}, {et~al.}}]{Virtanen2020}
{Virtanen}, P., {Gommers}, R., {Oliphant}, T.~E., {et~al.} 2020, \bibinfo{title}{{SciPy 1.0: fundamental algorithms for scientific computing in Python},} Nature Methods, 17, 261, \dodoi{10.1038/s41592-019-0686-2}

\bibitem[{S. {Wang} \& X. {Chen}(2019){Wang} \& {Chen}}]{Wang2019}
{Wang}, S., \& {Chen}, X. 2019, \bibinfo{title}{{The Optical to Mid-infrared Extinction Law Based on the APOGEE, Gaia DR2, Pan-STARRS1, SDSS, APASS, 2MASS, and WISE Surveys},} \apj, 877, 116, \dodoi{10.3847/1538-4357/ab1c61}

\bibitem[{J.~N. {Winn} {et~al.}(2004){Winn}, {Holman}, {Johnson}, {Stanek}, \& {Garnavich}}]{Winn2004}
{Winn}, J.~N., {Holman}, M.~J., {Johnson}, J.~A., {Stanek}, K.~Z., \& {Garnavich}, P.~M. 2004, \bibinfo{title}{{KH 15D: Gradual Occultation of a Pre-Main-Sequence Binary},} \apjl, 603, L45, \dodoi{10.1086/383089}

\bibitem[{E.~L. {Wright} {et~al.}(2010){Wright}, {Eisenhardt}, {Mainzer}, {Ressler}, {Cutri}, {et~al.}}]{Wright2010}
{Wright}, E.~L., {Eisenhardt}, P. R.~M., {Mainzer}, A.~K., {et~al.} 2010, \bibinfo{title}{{The Wide-field Infrared Survey Explorer (WISE): Mission Description and Initial On-orbit Performance},} \aj, 140, 1868, \dodoi{10.1088/0004-6256/140/6/1868}

\bibitem[{N.~L. {Zakamska} {et~al.}(2026){Zakamska}, {Pallathadka}, {Bizyaev}, {Merc}, {Owen}, {et~al.}}]{Zakamska2026}
{Zakamska}, N.~L., {Pallathadka}, G.~A., {Bizyaev}, D., {et~al.} 2026, \bibinfo{title}{{ASASSN-24fw: Candidate Gas-rich Circumsecondary Disk Occultation of a Main-sequence Star},} \aj, 171, 95, \dodoi{10.3847/1538-3881/ae1fd9}

\bibitem[{X. {Zhang} {et~al.}(2023){Zhang}, {Green}, \& {Rix}}]{Zhang2023}
{Zhang}, X., {Green}, G.~M., \& {Rix}, H.-W. 2023, \bibinfo{title}{{Parameters of 220 million stars from Gaia BP/RP spectra},} \mnras, 524, 1855, \dodoi{10.1093/mnras/stad1941}

\end{thebibliography}

\end{document}